\documentclass[11pt,a4paper]{article}
\usepackage{jheppub}
\usepackage{amsmath,amssymb}
\usepackage{mathtools}
\usepackage{booktabs}
\usepackage{enumerate}
\usepackage{xcolor}
\usepackage{graphicx}
\usepackage{tikz}
\usetikzlibrary{arrows,arrows.meta,decorations.markings,calc,positioning}

\numberwithin{equation}{section}

\def\cF{{\cal F}}
\def\cN{{\cal N}}
\def\cP{{\cal P}}
\def\cT{{\cal T}}
\def\cE{{\cal E}}
\def\cA{{\cal A}}
\newcommand{\Aut}{\text{Aut}}

\tikzset{
  fg/.style={baseline={(current bounding box.center)},
             every node/.style={circle,fill=black,inner sep=0.9pt}},
  den/.style={black,thin},
  num/.style={blue,thin,dashed},
  hl/.style={red,semithick},
  lab/.style={draw=none,fill=none,inner sep=1pt,font=\scriptsize},
}

\title{The four-point correlator integrand of planar $\mathcal{N}=4$ SYM at thirteen loops}
\author{Gabriele Dian}
\affiliation{Independent researcher}
\emailAdd{dian.gabriele@gmail.com}
\abstract{We determine the integrand of the four-point correlator of planar $\mathcal{N}=4$ super Yang--Mills theory at thirteen loops, using the cusp and triangle rules. Our computation rests on the observation that the $f$-graphs with nonzero coefficients form a connected graph-of-graphs, in which two graphs are joined whenever they appear in the same cusp or triangle equation. Assuming that this remains true at thirteen loops, we generate the ansatz together with the cusp equations from the nonzero twelve-loop graphs, so that most vanishing coefficients are never built, and test the result numerically against the square of the seventeen-point tree-level amplitude through the maximal light-like limit. We find two one-parameter families of $f$-graphs that these rules leave undetermined, and fix them with local cusp equations one loop higher. Finally, from local cusp equations at fourteen loops we compute the coefficient $132$ of the eighteen-point anti-prism, as the original Catalan conjecture predicts, and reduce that conjecture to two conjectures on the other graphs of its cusp equation.
}

\begin{document}
\maketitle

\section{Introduction}\label{sec:intro}

The integrand of the four-point correlator of half-BPS operators in planar $\cN=4$ super Yang--Mills (SYM) has a hidden permutation symmetry~\cite{Eden:2011we} which allows one to write it at each order in perturbation theory as a sum of graphs, called {\em $f$-graphs}, with rational coefficients~\cite{Eden:2011we,Eden:2012tu}. In the light-like limit the same integrand gives the square of the amplitude, both at four points and at higher points~\cite{Alday:2010zy,Eden:2010zz,Eden:2010ce,Eden:2011ku,Eden:2011we}, and thus these coefficients also carry information about planar scattering amplitudes.

Over the years these coefficients have been computed to successively higher orders~\cite{Eden:2011we,Eden:2012tu,Ambrosio:2013pba,Bourjaily:2015bpz}, up to ten loops in~\cite{Bourjaily:2016evz} with the triangle, square and pentagon rules. At eleven loops the new cusp rule of~\cite{He:2024cej} fixed all but one of the coefficients, the remaining one being fixed by the triangle rule, and this was followed by the remarkable twelve-loop computation of~\cite{Bourjaily:2025iad}.

In this paper we determine the integrand of the four-point correlator at thirteen loops, using the cusp and triangle rules and taking as input the correlator one loop below. The method differs from that of~\cite{He:2024cej,Bourjaily:2025iad} in the way the ansatz is constructed. From nine to twelve loops the number of $f$-graphs grows by more than a factor of twenty per loop, but at twelve loops only $35{,}503{,}735$ of the $619{,}981{,}403$ planar $f$-graphs have nonzero coefficients~\cite{Bourjaily:2025iad}. A different and interesting route to a scalable graphical bootstrap was explored in~\cite{Aliaj:2026roy}, where graph neural networks are trained to recognise the $d$-graphs all of whose $f$-graphs have vanishing coefficients, so that these can be discarded from the ansatz. Here we ask instead whether one can use the cusp equations themselves to find the graphs which have nonzero coefficients.

To see how this might work, consider joining two graphs whenever they occur in the same cusp equation. An interesting observation at lower loops is that, apart from the few graphs invisible to the cusp rule, the $f$-graphs with nonzero coefficients form a connected {\em graph-of-graphs}. Starting from the nonzero twelve-loop graphs we thus generate the thirteen-loop ansatz together with the cusp equations, avoiding an enumeration of the thirteen-loop $f$-graphs. Some nonzero graphs, however, are joined only to nonzero graphs of the same loop order, through equations whose right-hand side vanishes. Having found the graphs joined to the nonzero twelve-loop graphs, one must therefore follow the equations within the same loop order as well.

We have checked the connectivity property directly from five to ten loops, and from eight to twelve loops our method finds every nonzero graph. At thirteen loops a weaker property is sufficient, namely that every nonzero graph visible to the cusp rule is connected to a nonzero twelve-loop graph through a chain of nonzero graphs, and this is what we assume. We also assume that, at the end of the computation, the cusp equations already satisfied by the graphs found contain no further nonzero graphs whose contributions cancel, and that thirteen-loop $f$-graphs whose $d$-graph has connectivity less than three have vanishing coefficients (section~\ref{sec:assumptions}). For the few graphs invisible to the cusp rule we use the triangle rule and assume that this search finds all those with nonzero coefficients (section~\ref{sec:invisible}).

The resulting expansion contains $696{,}805{,}459$ nonzero coefficients, all multiples of $1/8$, with values between $-42$ and $14$. Extended by zero to all other $f$-graphs, these coefficients satisfy every $13\to12$ cusp and triangle equation exactly. As a further test of the method we have recomputed the twelve-loop correlator starting from eleven loops. The construction and its cost are described in section~\ref{sec:computation} and the checks in section~\ref{sec:results}.

However, the $13\to12$ rules no longer determine the correlator completely, and this statement does not depend on the assumptions above. Indeed, we find that the cusp rule leaves one free parameter in each of two families of $f$-graphs, with $1{,}238{,}161$ and $64$ members respectively, and that both parameters remain free on imposing the triangle and rung rules. Related kernels were found in~\cite{He:2024cej,Bourjaily:2025iad}, where the freedom was fixed by equations one loop higher or by the triangle rule. Here the two families together contain more than a million graphs and almost all their coefficients are nonzero, mostly $\pm1/4$. We fix the two parameters by constructing the $14\to13$ cusp equations locally around the families, taking the other thirteen-loop coefficients from our computation.

Whether every nonzero $f$-graph has been found is a separate question which cannot be answered simply by checking that our coefficients satisfy every $13\to12$ equation. The seventeen-point light-like limit of~\cite{Dian:companion} provides an independent test, which our result passes. However, in the evaluations made so far this limit is sensitive to only one combination of the two parameters, and it has the further limitations discussed in section~\ref{sec:lightlike}.

In recomputing the twelve-loop correlator we find agreement with~\cite{Bourjaily:2025iad} for all but one coefficient. For one of the two twelve-loop $f$-graphs without a double triangle the triangle equation gives $25/8$ and is not satisfied by the published value $57/8$. The companion paper~\cite{Dian:companion}, in which the light-like limit of the correlator and the square of the tree-level amplitude are computed independently, confirms $25/8$ at sixteen points, and the evidence is collected in appendix~\ref{app:twelve}.

The thirteen-loop data allow a further test of the generalised Catalan conjecture of~\cite{Bourjaily:2025iad} for the coefficients of polygon-framed fishnets. This conjecture holds for all such graphs up to twelve loops and for three of the four at thirteen loops. The fourth, however, is the first fishnet with two crossing long threads and has coefficient $3$ where the conjecture predicts $4$. In fact the value $3$ follows independently of our thirteen-loop computation from fifteen cusp equations and three published twelve-loop coefficients, listed in appendix~\ref{app:fishnet}.

In view of this counterexample it is interesting to return to the original Catalan conjecture of~\cite{Bourjaily:2016evz} for the coefficients of the anti-prisms. From the local fourteen-loop cusp equations and our thirteen-loop coefficients we obtain for the eighteen-point anti-prism the next signed Catalan number, $132$, as predicted in~\cite{Bourjaily:2016evz,Bourjaily:2025iad}.

We also find a simple structure in the cusp equation of the anti-prism~\cite{He:2024cej}. In suitable variables the closed formula of~\cite{Bourjaily:2025iad} for the coefficients of the other graphs in this equation is a product of signed Catalan numbers, one for each segment into which the endpoints of the numerator edges divide a band of triangles. If the endpoints alternate between the two polygons of the anti-prism, each segment contracts to a smaller anti-prism, while if they do not alternate the formula vanishes.

This suggests two conjectures which make no reference to Catalan numbers. For alternating endpoints the coefficient is conjectured to be the product of the coefficients of the smaller anti-prisms, whereas for non-alternating endpoints it is conjectured to vanish. At eighteen points all $494$ graphs of the equation satisfy the two conjectures. Together with the description of the graphs in the equation, which we have verified up to twenty-two points, these conjectures imply the Catalan conjecture at all loops. Independently of the two conjectures, the same computation proves that the values of the formula sum to zero for every anti-prism with $m\ge4$, as observed in~\cite{Bourjaily:2025iad} up to twenty-eight points.

The thirteen-loop coefficients, together with those at loops one to twelve in the same format, are described in appendix~\ref{app:data} and provided in~\cite{Dian:dataset}. We will release the implementation with the paper, and appendix~\ref{app:data} also describes how it was written.

This paper is structured as follows. In section~\ref{sec:fgraphs} we review the correlator, its expansion in $f$-graphs and its light-like limits, and in section~\ref{sec:rules} the cusp, triangle and rung rules. In section~\ref{sec:computation} we describe how the ansatz and the equations are generated together, the assumptions involved and the cost of the computation. Section~\ref{sec:families} then describes the two families left free by the $13\to12$ rules and how their parameters are fixed. In section~\ref{sec:results} we give the thirteen-loop coefficients and discuss the checks and their bearing on completeness. Section~\ref{sec:fishnets} discusses the polygon-framed fishnets and the counterexample to the generalised conjecture. Finally in section~\ref{sec:catalan} we consider the formula for the graphs in the cusp equation of the anti-prism, give the two conjectures and compute the eighteen-point coefficient. We conclude in section~\ref{sec:conclusions}. The appendices describe the data and code and give the cusp equations for the exceptional fishnet, the costs, the proofs of the structural statements and the correction to the twelve-loop coefficient.

\section{The correlator and \texorpdfstring{$f$}{f}-graphs}\label{sec:fgraphs}

In this section we review the integrand of the four-point correlator and its expansion in $f$-graphs, and fix the conventions used in the rest of the paper. We follow the conventions of~\cite{Bourjaily:2016evz}.

Consider the four-point function of the lightest half-BPS operators $\mathcal{O}(x)=\mathrm{tr}(\phi^2)(x)$ of planar $\cN=4$ super Yang--Mills (SYM). Its $\ell$-loop correction can be computed by $\ell$ insertions of the chiral Lagrangian~\cite{Eden:2011yp}, so that its integrand is a Born-level correlator of $4+\ell$ operators. Normalised suitably, this integrand is a rational function
\begin{align}
\cF^{(\ell)}(x_1,\ldots,x_4,x_5,\ldots,x_{4+\ell}) \ ,
\end{align}
and it was found in~\cite{Eden:2011we} that $\cF^{(\ell)}$ is invariant under all permutations of its $4+\ell$ arguments. This hidden symmetry treats the four external points and the $\ell$ integration points on an equal footing. $\cF^{(\ell)}$ has conformal weight four at each point, and only simple poles in the squared distances $x_{ij}^2:=(x_i-x_j)^2$~\cite{Eden:2011we,He:2024cej}. Throughout the paper $\ell$ denotes the loop order and $n=4+\ell$ the number of points.

\subsection*{\texorpdfstring{$f$}{f}-graphs}

These properties suggest expanding $\cF^{(\ell)}$ in permutation-invariant rational functions labelled by graphs~\cite{Eden:2011we,Eden:2012tu}. An {\em $f$-graph} on $n=4+\ell$ vertices has two kinds of edges: denominator edges, which form the set $D(f)$, and numerator edges, which form the multiset $N(f)$. Its function is
\begin{align}
f(x_1,\ldots,x_n) = \frac{1}{|\Aut(f)|}\sum_{\sigma\in S_n}\frac{\prod_{(ij)\in N(f)} x_{\sigma_i\sigma_j}^2}{\prod_{(ij)\in D(f)} x_{\sigma_i\sigma_j}^2}\ , \label{eq:fgraph}
\end{align}
so that every distinct term appears with coefficient one. Here $\Aut(f)$ is the automorphism group of the graph with both kinds of edges. We draw denominator edges as solid lines and numerator edges as dashed ones. The physical requirements translate into graphical ones:
\begin{itemize}
\item the denominator edges form a simple graph, the {\em $d$-graph} of $f$, because $\cF^{(\ell)}$ has only simple poles;
\item at every vertex the number of denominator edges minus the number of numerator edges is four, because $\cF^{(\ell)}$ has conformal weight four at every point;
\item in the planar theory the $d$-graph is planar.
\end{itemize}
In particular every vertex of a $d$-graph has degree at least four. Note that a numerator edge never joins two vertices joined by a denominator edge, since the two factors would cancel. The one exception to planarity is the single one-loop $f$-graph, the complete graph on five vertices, which is not planar~\cite{Bourjaily:2016evz}. The $\ell$-loop integrand is then
\begin{align}
\cF^{(\ell)}=\sum_i c^{(\ell)}_i f^{(\ell)}_i\ , \label{eq:Fexpansion}
\end{align}
where $i$ runs over all $\ell$-loop $f$-graphs and the coefficients $c^{(\ell)}_i$ are rational numbers. For example, at four loops there are three $f$-graphs, and
\begin{center}

\newcommand{\fgraphone}{\vcenter{\hbox{%
\begin{tikzpicture}[
    baseline={(current bounding box.center)},
    scale=0.4,
    every node/.style={circle,fill=black,inner sep=1pt},
    baseedge/.style={black,thin},
    dashededge/.style={blue,thin,dashed}
]
    \coordinate (A) at (0,3.6);
    \coordinate (B) at (0,0);
    \coordinate (C) at (1.55,2.25);
    \coordinate (D) at (0.95,1.25);
    \coordinate (E) at (0.32,1.70);
    \coordinate (F) at (0.88,2.45);
    \coordinate (G) at (1.58,1.32);
    \coordinate (H) at (3.10,1.75);

    \draw[baseedge] (A)--(B);
    \draw[baseedge] (A)--(H);
    \draw[baseedge] (B)--(H);
    \draw[baseedge] (A)--(E);
    \draw[baseedge] (A)--(F);
    \draw[baseedge] (A)--(C);
    \draw[baseedge] (B)--(E);
    \draw[baseedge] (B)--(D);
    \draw[baseedge] (B)--(G);
    \draw[baseedge] (E)--(F);
    \draw[baseedge] (E)--(D);
    \draw[baseedge] (F)--(D);
    \draw[baseedge] (F)--(C);
    \draw[baseedge] (D)--(C);
    \draw[baseedge] (D)--(G);
    \draw[baseedge] (C)--(G);
    \draw[baseedge] (C)--(H);
    \draw[baseedge] (G)--(H);

    \draw[dashededge] (A) to[bend left=1] (D);
    \draw[dashededge] (B) to[bend right=16] (C);

    \node at (A) {};
    \node at (B) {};
    \node at (C) {};
    \node at (D) {};
    \node at (E) {};
    \node at (F) {};
    \node at (G) {};
    \node at (H) {};
\end{tikzpicture}%
}}}

\newcommand{\fgraphtwo}{\vcenter{\hbox{%
\begin{tikzpicture}[
    baseline={(current bounding box.center)},
    scale=0.4,
    every node/.style={circle,fill=black,inner sep=1pt},
    baseedge/.style={black,thin},
    dashededge/.style={blue,thin,dashed}
]
    \coordinate (A) at (0,3.6);
    \coordinate (B) at (0,0);
    \coordinate (U) at (0.35,2.26);
    \coordinate (C) at (1.33,2.35);
    \coordinate (L) at (0.55,1.46);
    \coordinate (M) at (0.96,1.22);
    \coordinate (R) at (1.77,1.43);
    \coordinate (H) at (3.10,1.77);

    \draw[baseedge] (A)--(B);
    \draw[baseedge] (A)--(H);
    \draw[baseedge] (B)--(H);
    \draw[baseedge] (A)--(U);
    \draw[baseedge] (A)--(C);
    \draw[baseedge] (B)--(U);
    \draw[baseedge] (B)--(L);
    \draw[baseedge] (B)--(M);
    \draw[baseedge] (U)--(L);
    \draw[baseedge] (U)--(C);
    \draw[baseedge] (L)--(M);
    \draw[baseedge] (L)--(C);
    \draw[baseedge] (M)--(C);
    \draw[baseedge] (M)--(R);
    \draw[baseedge] (B)--(R);
    \draw[baseedge] (C)--(R);
    \draw[baseedge] (C)--(H);
    \draw[baseedge] (R)--(H);

    \draw[dashededge] (C) to[bend left=30] (B);
    \draw[dashededge] (C) to[bend right=30] (B);

    \node at (A) {};
    \node at (B) {};
    \node at (U) {};
    \node at (C) {};
    \node at (L) {};
    \node at (M) {};
    \node at (R) {};
    \node at (H) {};
\end{tikzpicture}%
}}}

\newcommand{\fgraphthree}{\vcenter{\hbox{%
\begin{tikzpicture}[
    baseline={(current bounding box.center)},
    scale=0.4,
    every node/.style={circle,fill=black,inner sep=1pt},
    baseedge/.style={black,thin},
    dashededge/.style={blue,thin,dashed}
]
    \coordinate (L)  at (0,1.7);
    \coordinate (T)  at (1.2,3.3);
    \coordinate (R)  at (2.4,1.7);
    \coordinate (Bo) at (1.2,0.1);
    \coordinate (UL) at (0.82,2.05);
    \coordinate (UR) at (1.58,2.05);
    \coordinate (DL) at (0.82,1.25);
    \coordinate (DR) at (1.58,1.25);

    \draw[baseedge] (L)--(T)--(R)--(Bo)--(L);
    \draw[baseedge] (L)--(UL);
    \draw[baseedge] (L)--(DL);
    \draw[baseedge] (T)--(UL);
    \draw[baseedge] (T)--(UR);
    \draw[baseedge] (R)--(UR);
    \draw[baseedge] (R)--(DR);
    \draw[baseedge] (Bo)--(DL);
    \draw[baseedge] (Bo)--(DR);
    \draw[baseedge] (UL)--(UR);
    \draw[baseedge] (UL)--(DL);
    \draw[baseedge] (UR)--(DR);
    \draw[baseedge] (DL)--(DR);

    \node at (L) {};
    \node at (T) {};
    \node at (R) {};
    \node at (Bo) {};
    \node at (UL) {};
    \node at (UR) {};
    \node at (DL) {};
    \node at (DR) {};
\end{tikzpicture}%
}}}

\begin{center}
\resizebox{0.8\linewidth}{!}{%
\begin{tabular}{c c c c c c}
$\displaystyle \cF^{(4)}=$ & $\fgraphone$ & $+$ & $\fgraphtwo$ & $-$ & $\fgraphthree$ \ . \\
& {\small $f^{(4)}_{1}$} & & {\small $f^{(4)}_{2}$} & & {\small $f^{(4)}_{3}$}
\end{tabular}%
}
\end{center}

\end{center}
Determining $\cF^{(\ell)}$ thus amounts to finding the coefficients $c^{(\ell)}_i$, most of which vanish: at twelve loops, for example, only $35{,}503{,}735$ of the $619{,}981{,}403$ planar $f$-graphs have a nonzero coefficient~\cite{Bourjaily:2025iad}.

Throughout this paper we count unlabelled $f$-graphs, that is, graphs up to isomorphism with both kinds of edges taken into account.%
\footnote{Counting plane embeddings can give a different answer only for $d$-graphs that are not 3-connected. For example, there are $2{,}707$ planar $f$-graphs at eight loops~\cite{He:2024cej} but $2{,}709$ plane-embedded ones~\cite{Bourjaily:2016evz}.}
By the connectivity of a $d$-graph we always mean its vertex connectivity, and a $d$-graph is called nonzero if at least one of the corresponding $f$-graphs is nonzero. Each count specifies whether it refers to $f$-graphs, nonzero $f$-graphs or $d$-graphs.

\subsection*{Light-like limits}

The coefficients determine much more than the correlator. In the limit where consecutive points become light-like separated, $x^2_{i,i+1}\to0$ for the points of a polygon with $p$ vertices, the correlator becomes the square of the amplitude~\cite{Alday:2010zy,Eden:2010zz,Eden:2010ce,Eden:2011ku,Eden:2011we}. With
\begin{align}
\xi^{(p)}:=\prod_{a=1}^{p}x^2_{a\,a+1}\,x^2_{a\,a+2}\ ,
\end{align}
where the indices are understood modulo $p$,
the four-point light-like limit gives the square of the four-point amplitude~\cite{Eden:2011we,Bourjaily:2016evz},
\begin{align}
\lim_{\text{4-point light-like}}\big(\xi^{(4)}\cF^{(\ell)}\big)=\frac12\big((\cA_4)^2\big)^{(\ell)}\ , \label{eq:LL4}
\end{align}
and the $n$-point light-like limit with $n=4+\ell$, the {\em maximal} light-like limit, gives the square of the $n$-point tree-level superamplitude~\cite{Eden:2010ce,Eden:2011ku,Ambrosio:2013pba,Bourjaily:2016evz,Heslop:2018zut},
\begin{align}
\lim_{\text{$n$-point light-like}}\big(\xi^{(n)}\cF^{(n-4)}\big)=\frac12\sum_{k=0}^{n-4}\cA_{n,k}\,\cA_{n,n-4-k}\Big/\cA_{n,n-4}\ , \label{eq:LLn}
\end{align}
where $\cA_{n,k}$ is the tree-level N$^k$MHV superamplitude divided by the MHV tree amplitude, and the ratio of Grassmann polynomials is understood as in~\cite{Bourjaily:2016evz,Heslop:2018zut}. On the left-hand side of~\eqref{eq:LLn} each of the $n$ vanishing factors $x^2_{a\,a+1}$ in $\xi^{(n)}$ must be cancelled by a denominator, and thus only those $f$-graphs whose $d$-graph contains a Hamiltonian $n$-cycle can contribute.

The right-hand side of~\eqref{eq:LLn}, on the other hand, is a sum of products of parity-conjugate amplitudes. In~\cite{Dian:2021idl} such products were obtained as the canonical forms of amplituhedron-like geometries and written as sums over pairs of on-shell diagrams, and their sum was related to the squared amplituhedron of~\cite{Eden:2017fow}. That work is the starting point of the companion paper~\cite{Dian:companion}, which evaluates both sides of~\eqref{eq:LLn} independently at $n=16$ and $n=17$; we use its results in section~\ref{sec:results} and appendix~\ref{app:twelve}.

\newcommand{\figpinch}{%
\begin{tikzpicture}[fg,scale=0.9]
  \begin{scope}
    \coordinate (v1) at (-1,0); \coordinate (v2) at (0,0.8);
    \coordinate (v3) at (1,0);  \coordinate (vn) at (0,-0.8);
    \draw[den] (v1)--++(-0.5,0.4); \draw[den] (v1)--++(-0.5,-0.4);
    \draw[den] (v3)--++(0.5,0.4);  \draw[den] (v3)--++(0.5,-0.4);
    \draw[den] (v2)--++(0,0.55); \draw[den] (vn)--++(0,-0.55);
    \draw[hl] (v1)--(v2)--(v3)--(vn)--(v1); \draw[hl] (v2)--(vn);
    \foreach \p in {v1,v2,v3,vn} \node at (\p) {};
    \node[lab,above=2pt] at (v1) {$1$}; \node[lab,above right] at (v2) {$\,2$};
    \node[lab,above=2pt] at (v3) {$3$}; \node[lab,below right] at (vn) {$\,n$};
  \end{scope}
  \node[draw=none,fill=none] at (2.3,0) {$\xrightarrow{\ \cP\ }$};
  \begin{scope}[shift={(4.6,0)}]
    \coordinate (v1) at (-1,0); \coordinate (v2) at (0,0.5); \coordinate (v3) at (1,0);
    \draw[den] (v1)--++(-0.5,0.4); \draw[den] (v1)--++(-0.5,-0.4);
    \draw[den] (v3)--++(0.5,0.4);  \draw[den] (v3)--++(0.5,-0.4);
    \draw[den] (v2)--++(0,0.55); \draw[den] (v2)--++(0,-0.55);
    \draw[den] (v1) to[bend right=50] (v3);
    \draw[hl] (v1)--(v2)--(v3);
    \foreach \p in {v1,v2,v3} \node at (\p) {};
    \node[lab,above=2pt] at (v1) {$1$}; \node[lab,above right] at (v2) {$\,2$};
    \node[lab,above=2pt] at (v3) {$3$};
  \end{scope}
\end{tikzpicture}}

\newcommand{\figtriangle}{%
\begin{tikzpicture}[fg,scale=0.9]
  \begin{scope}
    \coordinate (a) at (-0.5,-0.3); \coordinate (b) at (0.5,-0.3); \coordinate (c) at (0,0.5);
    \draw[den] (a)--++(-0.5,-0.3); \draw[den] (a)--++(-0.3,-0.55);
    \draw[den] (b)--++(0.5,-0.3);  \draw[den] (b)--++(0.3,-0.55);
    \draw[den] (c)--++(-0.3,0.5);  \draw[den] (c)--++(0.3,0.5);
    \draw[hl] (a)--(b)--(c)--(a);
    \foreach \p in {a,b,c} \node at (\p) {};
  \end{scope}
  \node[draw=none,fill=none] at (1.5,0) {$\xrightarrow{\ \cT\ }$};
  \begin{scope}[shift={(3,0)}]
    \coordinate (o) at (0,0);
    \draw[den] (o)--++(-0.6,-0.3); \draw[den] (o)--++(-0.35,-0.6);
    \draw[den] (o)--++(0.6,-0.3);  \draw[den] (o)--++(0.35,-0.6);
    \draw[den] (o)--++(-0.3,0.6);  \draw[den] (o)--++(0.3,0.6);
    \node[fill=red] at (o) {};
  \end{scope}
  \node[draw=none,fill=none] at (4.6,0) {$\xleftarrow{\ \cE\ }$};
  \begin{scope}[shift={(6.2,0)}]
    \coordinate (a) at (-0.45,0); \coordinate (b) at (0.45,0);
    \draw[den] (a)--++(-0.5,0.35); \draw[den] (a)--++(-0.6,0); \draw[den] (a)--++(-0.5,-0.35);
    \draw[den] (b)--++(0.5,0.35);  \draw[den] (b)--++(0.6,0);  \draw[den] (b)--++(0.5,-0.35);
    \draw[hl] (a)--(b);
    \foreach \p in {a,b} \node at (\p) {};
  \end{scope}
\end{tikzpicture}}

\newcommand{\figrung}{%
\begin{tikzpicture}[fg,scale=0.9]
  \begin{scope}
    \coordinate (a) at (-0.5,0.5); \coordinate (b) at (0.5,0.5);
    \coordinate (c) at (0.5,-0.5); \coordinate (d) at (-0.5,-0.5);
    \foreach \p/\dx/\dy in {a/-0.4/0.4,b/0.4/0.4,c/0.4/-0.4,d/-0.4/-0.4}
      {\draw[den] (\p)--++(\dx,0); \draw[den] (\p)--++(0,\dy);}
    \draw[hl] (a)--(b)--(c)--(d)--(a);
    \foreach \p in {a,b,c,d} \node at (\p) {};
  \end{scope}
  \node[draw=none,fill=none] at (1.75,0) {$\Longleftrightarrow$};
  \begin{scope}[shift={(3.5,0)}]
    \coordinate (a) at (-0.5,0.5); \coordinate (b) at (0.5,0.5);
    \coordinate (c) at (0.5,-0.5); \coordinate (d) at (-0.5,-0.5); \coordinate (o) at (0,0);
    \foreach \p/\dx/\dy in {a/-0.4/0.4,b/0.4/0.4,c/0.4/-0.4,d/-0.4/-0.4}
      {\draw[den] (\p)--++(\dx,0); \draw[den] (\p)--++(0,\dy);}
    \draw[hl] (a)--(b)--(c)--(d)--(a);
    \draw[den] (o)--(a); \draw[den] (o)--(b); \draw[den] (o)--(c); \draw[den] (o)--(d);
    \draw[num] (a) to[bend left=22] (c);
    \draw[num] (b) to[bend left=22] (d);
    \foreach \p in {a,b,c,d,o} \node at (\p) {};
  \end{scope}
\end{tikzpicture}}

\section{Graphical rules}\label{sec:rules}

In this section we recall the three graphical rules that we use. Each follows from a limit of the correlator and gives linear equations between the coefficients at $\ell$ and $\ell-1$ loops. We state each one in the form in which our implementation uses it.

\subsection{The cusp rule}

The cusp (or double-triangle) rule of~\cite{He:2024cej} follows from the Sudakov double-logarithmic divergence of the correlator in the limit $x_{12}^2,x_{23}^2\to0$, in which the points $x_1,x_2,x_3$ form a light-like cusp. Its derivation needs only one-loop input, the cusp anomalous dimension at one loop, and gives~\cite{He:2024cej}
\begin{align}
\lim_{\substack{x_{12}^2,x_{23}^2\to0\\x_{n}\to x_2}}\frac{x_{12}^2x_{23}^2x_{1n}^2x_{2n}^2x_{3n}^2}{x_{13}^2}\,\cF^{(\ell)} = 2\lim_{x_{12}^2,x_{23}^2\to0}x_{12}^2x_{23}^2\,\cF^{(\ell-1)}\ , \label{eq:cusplimit}
\end{align}
with $n=4+\ell$. Only the terms of $\cF^{(\ell)}$ containing the five denominators $x_{12}^2x_{23}^2x_{1n}^2x_{2n}^2x_{3n}^2$, i.e., a {\em double triangle}, survive on the left, and only the terms of $\cF^{(\ell-1)}$ containing a {\em cusp} $x_{12}^2x_{23}^2$ survive on the right. Graphically, the limit $x_n\to x_2$ is the {\em pinch}
\begin{align}
\cP:\quad \vcenter{\hbox{\figpinch}}\ , \label{eq:pinch}
\end{align}
which removes the shared edge $2n$, identifies the vertex $n$ with $2$, keeps one copy of each of the cusp edges $12$ and $23$, and adds the denominator edge $13$. Factors that then join the same two vertices are combined, so the new edge may cancel a numerator edge $13$. The image has a double pole if $13$ was already a denominator edge, or if $n$ and $2$ had a common neighbour other than $1$ and $3$. Write $f^{\diamond}$ for an $f$-graph with a highlighted double triangle and $f^{\vee}$ for an $f$-graph with a highlighted cusp, and $|f^{\diamond}|$, $|f^{\vee}|$ for the orders of their automorphism groups, whose elements must map the highlighted subgraph to itself. Comparing the coefficients of each cusp-highlighted graph on the two sides of~\eqref{eq:cusplimit} gives one equation for every $f^{\vee}$~\cite{He:2024cej}:
\begin{align}
\sum_{f^{\diamond}_{i}\,:\,\cP(f^{\diamond}_{i})=f^{\vee}}\frac{|f^{\vee}|}{|f^{\diamond}_{i}|}\,c^{(\ell)}_i = c^{(\ell-1)}(f^{\vee})\ . \label{eq:cusprule}
\end{align}
The sum runs over all highlighted $\ell$-loop $f$-graphs that pinch to $f^{\vee}$. We call this set the {\em fibre} of $f^{\vee}$.

The right-hand side is the coefficient of the $(\ell-1)$-loop $f$-graph underlying $f^{\vee}$. It vanishes when the image has a double pole or is not planar~\cite{He:2024cej,Bourjaily:2025iad}, with one exception at $\ell-1=1$, where the image can be the non-planar one-loop $f$-graph. We also set it to zero when the image is disconnected, since the expansion of the connected correlator contains no disconnected $f$-graphs. This convention is not stated in~\cite{He:2024cej,Bourjaily:2025iad}; it is consistent with the published coefficients, which satisfy every cusp equation up to $11\to10$.

An $f$-graph without a double triangle appears in no equation~\eqref{eq:cusprule} at its own loop order. We call such graphs {\em DT-less}, or {\em invisible} to the cusp rule, and the others {\em visible}. DT-less graphs first appear at eight loops~\cite{He:2024cej}.

\subsection{The triangle rule}

The triangle rule of~\cite{Bourjaily:2016evz} follows from the Euclidean short-distance limit $x_2\to x_1$, where the logarithmic divergence of the correlator is fixed by the one-loop anomalous dimension of the Konishi operator~\cite{Eden:2012tu,Eden:2012fe}. Let $\cT$ shrink a triangle of an $f$-graph to a point, and let $\cE$ shrink an edge to a point. Here a triangle means any three mutually adjacent vertices, as in the derivation of~\cite{He:2024cej}. Each operator sums over all such subgraphs of every graph, weighted by the ratio of the symmetry factors of image and pre-image. The rule is~\cite{Bourjaily:2016evz}
\begin{align}
\cT\big(\cF^{(\ell)}\big)=2\,\cE\big(\cF^{(\ell-1)}\big)\ ,\qquad \vcenter{\hbox{\figtriangle}}\ . \label{eq:trianglerule}
\end{align}
The images are multigraphs and no longer $f$-graphs, and each distinct image $M$ gives one equation, in which an $f$-graph $f$ with $m(f)$ triangles that shrink to $M$ has weight $m(f)\,|\Aut(M)|/|\Aut(f)|$, and the edges on the right-hand side are weighted in the same way. A {\em site} is one such image together with its equation. The triangle rule applies to every $f$-graph with a triangle, including the DT-less ones whose coefficients cannot be fixed by the cusp rule.

\subsection{The rung rule}

Consider an $f$-graph whose $d$-graph has a square face, and insert a vertex in this face, joined to the four corners, with numerators on both diagonals. The rung (or square) rule~\cite{Bern:1997nh,Eden:2012tu,Bourjaily:2016evz} states that the resulting $f$-graph has the same coefficient as the original one,
\begin{align}
\vcenter{\hbox{\figrung}}\ . \label{eq:rungrule}
\end{align}
As pointed out in~\cite{He:2024cej,Bourjaily:2025iad}, the rung rule is a special case of the cusp rule. The graph on the right of~\eqref{eq:rungrule} has double triangles at the new vertex, and pinching one of them gives back the graph on the left with a highlighted cusp, whose two edges are sides of the square face. When that highlighted graph has no other pre-image and the pre-image has weight one, \eqref{eq:cusprule} reduces to the equality of the two coefficients. Appendix~\ref{app:proofs} gives a sufficient condition for this. We use the rule in a slightly more general form, in which the four neighbours of the new vertex form a square and the numerators on its diagonals may have cancelled against denominators. Removing the vertex and its four edges then multiplies the rest of the graph by $1/(x^2_{13}x^2_{24})$, with $1,2,3,4$ the corners in cyclic order. If the resulting graph has a double pole we do not use it, while if it is non-planar the coefficient of the graph before removal of the vertex vanishes, with the exception of the octahedron at two loops, whose image is the one-loop $f$-graph.

\subsection*{Examples}

Consider first the cusp rule at three loops, where the unique planar $f$-graph has two inequivalent double triangles, both of which pinch to cusps of the unique two-loop $f$-graph and thus give the same equation $c^{(3)}_1=c^{(2)}_1$~\cite{He:2024cej}. At four loops, with the $f$-graphs numbered as in section~\ref{sec:fgraphs}, the cusp equations are
\begin{align}
c^{(4)}_1=c^{(3)}_1\ ,\qquad c^{(4)}_2=c^{(3)}_1\ ,\qquad c^{(4)}_1+c^{(4)}_3=0\ . \label{eq:fourloop}
\end{align}
The last equation comes from a non-planar image, so that its right-hand side vanishes, and it relates two coefficients at the same loop order. Indeed, both $f^{(4)}_1$ and the anti-prism $f^{(4)}_3$ pinch to this image, and with $c^{(3)}_1=1$ we thus recover the coefficients $1$, $1$ and $-1$.

For the triangle rule, consider the three seven-loop $f$-graphs drawn in the example of~\cite[section~3.2]{Bourjaily:2016evz}, labelled $1,2,3$ there, whose highlighted triangles shrink to the same image as one edge of the six-loop $f$-graph. The triangle rule gives
\begin{align}
c^{(7)}_1+2\,c^{(7)}_2+c^{(7)}_3=2\,c^{(6)}_1\ ,
\end{align}
where the factor $2$ in front of $c^{(7)}_2$ is the ratio of the symmetry factors of image and pre-image, and the values $c^{(7)}_{1,2,3}=1,1,-1$ and $c^{(6)}_1=1$ satisfy it.

\section{From twelve to thirteen loops}\label{sec:computation}

In this section we describe how we compute the thirteen-loop coefficients from the twelve-loop ones, under which assumptions, and what it costs. The $13\to12$ rules leave two parameters free, which we fix in section~\ref{sec:families}; the resulting vector and its checks are the subject of section~\ref{sec:results}. The input is the nonzero sector of the twelve-loop correlator: the $35{,}503{,}735$ nonzero coefficients of~\cite{Bourjaily:2025iad}, with one of them changed from $57/8$ to $25/8$, the value that satisfies the triangle equation of its graph (appendix~\ref{app:twelve}).

\subsection{Generating the ansatz and the equations together}

The method of~\cite{Bourjaily:2025iad} first generates all $\ell$-loop $f$-graphs and then applies the cusp rule to each of them. At thirteen loops the first step alone is a problem: from nine to twelve loops the number of $f$-graphs grows by a factor of more than twenty per loop (table~\ref{tab:counts}), and at twelve loops fewer than six per cent of them have a nonzero coefficient~\cite{Bourjaily:2025iad}. The idea is to use the cusp rule itself to generate the ansatz together with the cusp equations. At thirteen loops the ansatz is therefore an output of the computation, and only the part of the zero sector reached by the equations is ever built.

Consider a cusp-highlighted twelve-loop graph $f^{\vee}$, and note that to form the sum in~\eqref{eq:cusprule} one needs precisely the fibre of this graph, that is, all highlighted thirteen-loop $f$-graphs $f^{\diamond}$ with $\cP(f^{\diamond})=f^{\vee}$. Thus by inverting the pinch~\eqref{eq:pinch} we obtain both the thirteen-loop $f$-graphs in the fibre and one equation relating their coefficients, and we call this {\em opening} the fibre.

To invert the pinch, split the cusp vertex $2$ into two vertices joined by an edge and distribute its other neighbours and numerators between them in every way which gives a planar $f$-graph. Note that a third vertex can be joined to one of the two vertices by a denominator and to the other by a numerator, since the two factors cancel in the pinch.

If the {\em host} of $f^\vee$, that is, its $d$-graph without the edge $13$, is simple, planar and 3-connected, the splittings have a closed description in terms of the faces around the cusp in the unique embedding of the host (appendix~\ref{app:proofs}). In the simplest case the fibre consists of a single graph which can be written down directly, and the rung rule~\eqref{eq:rungrule} is an example of this.

The double triangles of each new graph can in turn be pinched, and we say that the graph {\em reaches} the fibres corresponding to the resulting images. However, not all these fibres are opened.

Call a graph already found {\em determined} if the equations opened so far fix its coefficient, and {\em undetermined} otherwise. Suppose now that all the members so far found in a given fibre are determined and that their contributions add up to the right-hand side of the equation, in which case the fibre is called {\em balanced}. The contributions of any undiscovered members must then sum to zero, although this alone does not imply that they vanish individually. In the computation we leave balanced fibres unopened and proceed as follows.
\begin{enumerate}
\item Start from the rung-rule pre-images of the nonzero twelve-loop graphs, which inherit their coefficients, test every fibre of every nonzero twelve-loop graph, and open those that are not balanced.
\item Solve the equations found so far, test the fibres reached by the graphs that have become nonzero, and open those that are not balanced. Repeat until no new nonzero or undetermined graph appears.
\item Open every fibre reached by a graph that is still undetermined, and solve the whole system exactly.
\item Repeat step 2 from the graphs that became nonzero in step 3, and then step 3 if new undetermined graphs appear.
\end{enumerate}
The right-hand side of each equation is the coefficient of the twelve-loop graph underlying $f^\vee$, taken from the input, or zero if the image has a double pole, is not planar or is disconnected.

Every newly discovered graph is first tested with the rung rule. If one of its rung-rule images is a twelve-loop $f$-graph, it inherits that coefficient, which is zero if the image is not among the nonzero twelve-loop graphs. If one of its images is non-planar without a double pole, its coefficient is zero. The graphs found to vanish in this way, about $1.52\times10^9$ of the $2.66\times10^9$ thirteen-loop graphs discovered, are recorded as zero and not followed further. We also set to zero every thirteen-loop $f$-graph whose $d$-graph has vertex connectivity less than three. This is an assumption, to which we return below.

Not opening balanced fibres is essential at this scale: of the $13{,}253{,}894{,}564$ fibres that the computation reaches, it opens $3{,}079{,}612{,}746$, which are our cusp equations. At twelve loops, opening every fibre that a nonzero graph reaches costs about four times as much in our Python implementation. At the end of the computation we check, for every one of the $10{,}174{,}281{,}818$ fibres that a nonzero graph reaches but that was never opened, that the known contributions equal the right-hand side.

All arithmetic is exact. Coefficients are stored as integers times $2^{-16}$, with every operation checked for overflow, and every equation is finally checked by a separate exact program in rational arithmetic, which shares no code with the main one.

\subsection{Which graphs are found}\label{sec:assumptions}

The procedure finds every nonzero visible thirteen-loop graph if the following three statements hold:
\begin{enumerate}
\item[(i)] every nonzero visible $f$-graph is connected to a nonzero twelve-loop $f$-graph by a chain of nonzero $f$-graphs, in which any two consecutive graphs appear in the same cusp equation;
\item[(ii)] at the end of the computation, no fibre that was tested and never opened contains undiscovered members with nonzero coefficients, which would have to cancel among themselves;
\item[(iii)] $f$-graphs whose $d$-graph has connectivity less than three have vanishing coefficients.
\end{enumerate}
To see this, suppose that a nonzero visible graph has been missed, follow its chain from the twelve-loop end and let $g$ be the first graph which has not been found. The graph immediately preceding $g$ is then either a nonzero twelve-loop graph or a graph already found.

Consider the fibre in which this predecessor occurs together with $g$. If the predecessor is a twelve-loop graph the fibre has been tested, and the same is true if the coefficient of the predecessor was determined in steps 1 and 2, since this coefficient is nonzero. In either case it follows from~(ii) that the fibre has been opened. If, on the other hand, the predecessor was still undetermined at step 3, all its fibres have been opened. Thus in every case opening the fibre would have found $g$, which is a contradiction.

Here it is important that the coefficients assigned along the way are correct, and indeed each follows from equations with all their members present, from the rung rule or from~(iii).

Statement~(i) concerns the {\em graph-of-graphs} obtained by joining two $f$-graphs whenever they appear in the same cusp equation. In fact, from five to ten loops we find a stronger property in the complete data. At each order the nonzero graphs at $\ell$ and $\ell-1$ loops form a connected graph-of-graphs, with the single exception of the DT-less graph at eight loops.

Note that some graphs are connected only through equations with vanishing right-hand side, in particular those with a non-planar image. This is why, in addition to the fibres of the nonzero twelve-loop graphs, the procedure tests those reached by every nonzero graph. A connection through the triangle rule alone would likewise be insufficient since the procedure does not follow the triangle equations.

At eleven and twelve loops we have not tested~(i) separately, but at these orders, as at eight, nine and ten loops, our method finds every nonzero graph (section~\ref{sec:results}), so that~(ii) holds as well. Statement~(iii) agrees with the complete data up to twelve loops~\cite{Bourjaily:2016evz,Bourjaily:2025iad} and we have derived it from the cusp rule up to $n=14$ points. At thirteen loops all three statements are assumptions and a fourth is needed for the DT-less graphs (section~\ref{sec:invisible}); how the result tests these assumptions is discussed in section~\ref{sec:coverage}.

\subsection{Graphs invisible to the cusp rule}\label{sec:invisible}

It remains to find the graphs that are invisible to the cusp rule. A DT-less $f$-graph appears in no equation~\eqref{eq:cusprule} at its own loop order and thus is never generated by the procedure above. Such graphs are rare, with one at eight loops, none at nine and ten, one at eleven and two at twelve, all with nonzero coefficients~\cite{He:2024cej,Bourjaily:2025iad}.

Every planar $f$-graph does, however, have a triangle. A nonzero DT-less graph must therefore occur in some triangle equation~\eqref{eq:trianglerule} together with another nonzero graph at the same order or a nonzero lower-loop term. To find such graphs we shrink every triangle of every nonzero thirteen-loop graph found so far and collapse every edge of every nonzero twelve-loop graph. If an image contains a double triangle which does not touch the vertex created by the shrinking, every pre-image contains the same double triangle and the image can be discarded. We then generate all DT-less pre-images of the few hundred remaining images. At twelve loops this procedure generates exactly the two known graphs from the computed vector alone.

At thirteen loops it finds three nonzero DT-less graphs, from $16{,}767{,}350{,}087$ triangle orbits and $1{,}388{,}488{,}664$ edge orbits. Their $11$ triangle equations have rank three and are consistent, and give
\begin{align}
c^{(13)} = \frac34\ ,\qquad 4\ ,\qquad -\frac{15}{4} \ , \label{eq:dtless}
\end{align}
for graphs with automorphism groups of orders $2$, $12$ and $4$, which we give in appendix~\ref{app:data}. The two families of section~\ref{sec:families} do not affect these values, because their parameters cancel in every triangle equation. In obtaining the values we set to zero every thirteen-loop $f$-graph that the computation did not find. This search finds every nonzero DT-less graph provided that
\begin{enumerate}
\item[(iv)] every nonzero DT-less $f$-graph appears in at least one triangle equation together with a nonzero visible graph or a nonzero lower-loop term.
\end{enumerate}
To see why this fourth assumption is needed in addition to the previous three, consider a set of DT-less graphs whose contributions cancel among themselves in every triangle equation, and which would therefore escape the search. Thus, whereas the lower-loop counts are obtained from complete lists of $f$-graphs, it is not known whether three is the total at thirteen loops.

\subsection{Cost}

Our twelve-loop computation, run end to end from the eleven-loop data with an earlier build of the same program, takes $94$ minutes on one node with $128$ physical cores (two AMD EPYC 9534) and 768\,GB of memory, i.e., about $200$ core-hours. For comparison, the computation of~\cite{Bourjaily:2025iad} took about $22{,}200$ core-hours to generate the equations and three days to solve them. Our thirteen-loop computation takes about $72$ hours on one such node at a time, i.e., about $9{,}300$ core-hours, with a peak of $406$\,GiB of memory and $0.73$\,TB of disk. Of this, $27$ hours are the final check of the unopened fibres, which a larger memory budget would shorten. These figures include the checks of section~\ref{sec:results}. Appendix~\ref{app:costs} gives the breakdown.

\section{What the rules leave free}\label{sec:families}

In this section we ask how much of the thirteen-loop correlator is determined by the $13\to12$ rules. As we will see, the $13\to12$ equations constrain the coefficients in two families of graphs but leave one parameter free in each. We fix both parameters by considering local $14\to13$ cusp equations, and the light-like limit confirms one combination of the two (section~\ref{sec:lightlike}).

It is in fixing the parameters that the assumptions on the thirteen-loop coefficients enter. In the local equations we assign zero to the coefficients of all thirteen-loop $f$-graphs that our computation did not find and retain the zeros assumed for $d$-graphs of connectivity less than three (section~\ref{sec:assumptions}). The local computation also uses the twelve-loop input with the coefficient $25/8$ of appendix~\ref{app:twelve}.

\subsection{Two one-parameter families}

At twelve loops the $12\to11$ cusp equations determine every visible coefficient except one pair of `next-to-invisible' $f$-graphs, whose coefficients they relate but do not fix, and the triangle rule then fixes the pair~\cite{Bourjaily:2025iad}. At thirteen loops the same phenomenon occurs on a much larger scale, and the triangle rule no longer resolves it. Before the final exact solve of section~\ref{sec:computation}, $1{,}311{,}623$ thirteen-loop coefficients are still undetermined, in $19{,}316{,}127$ equations. The system is consistent and has rank $1{,}311{,}621$, leaving two parameters free. To see which coefficients depend on these parameters, it is useful to decompose the system into its three connected components:
\begin{itemize}
\item a component of $73{,}398$ unknowns, which the equations determine completely ($57{,}965$ of them are nonzero);
\item a {\em large family} of $1{,}238{,}161$ $f$-graphs in $18{,}625{,}233$ equations;
\item a {\em small family} of $64$ $f$-graphs in $368$ equations.
\end{itemize}
On each of the two families the solution set is a line,
\begin{align}
x = x_0 + s\, v\ , \label{eq:family}
\end{align}
where $x$ is the vector of the family's coefficients, $x_0$ is one solution, $s$ is a free parameter and $v$ spans the kernel of the family's equations. The kernel vector $v$ is nonzero on every member, so the cusp rule determines no single coefficient in either family, but only combinations of them. We normalise the kernel vectors so that the entries of $v$ are $\pm1$ in the small family, and $\pm1/2$, $\pm1$ and, once, $2$ in the large one, and take as $x_0$ the solution in which one chosen member with $v=1$ vanishes, so that $s$ is the coefficient of that member. We write $s_{\rm L}$ and $s_{\rm S}$ for the parameters of the large and of the small family.

Nearly all of the large family's equations, $17{,}764{,}828$ of them, contain exactly two unknowns, almost always with equal weights and so fixing their sum. Since the weights are positive, the two entries of $v$ have opposite signs. The graph of these pairs is bipartite, and on each of its connected components the kernel vector alternates in sign between the two sides, up to powers of two. We have not found an invariant of the $f$-graphs that explains the pairing.\footnote{It is not the vertex connectivity, the order of the automorphism group, the numbers of double-triangle or triangle orbits, or the degree sequence.}

Consider now the triangle rule. The $29{,}993{,}577$ triangle orbits of the $1{,}238{,}225$ members shrink onto $4{,}299{,}011$ triangle-rule sites, and at every such site the coefficient of each parameter $s$ cancels, independently of which other graphs the computation discovered. Thus if the triangle equations hold for one choice of the parameters they hold for every choice. Furthermore, no member has the configuration of the rung rule~\eqref{eq:rungrule}, so that this rule gives no equation on either family.

The two kernel directions, extended by zero to all other $f$-graphs, therefore solve the homogeneous equations of all three $13\to12$ rules. Since all the equations in which the members appear have been opened, this conclusion holds whether or not our computation has found every nonzero graph. The three rules leave the thirteen-loop correlator undetermined and at least two parameters must be fixed by other means.

\subsection{Fixing the families one loop up}

In~\cite{He:2024cej} it was observed that the $(n{+}1)\to n$ cusp equations determine all $n$-point coefficients, including those of graphs invisible at $n$ points, as well as the visible $(n{+}1)$-point ones, at least up to $n=14$. This suggests looking at the $14\to13$ cusp equations, i.e., $18\to17$ in the number of points. The full fourteen-loop system is far out of reach, but the equations that involve the families are not. We generate them locally: starting from the $64$ members of the small family as images, we open their fibres, pinch the double triangles of the new fourteen-loop graphs, open the fibres of the images obtained in this way, and so on. We solve the resulting system exactly, with every fourteen-loop coefficient and the two parameters as unknowns. The thirteen-loop coefficients outside the families are those determined in section~\ref{sec:computation}, and those of the families are written as~\eqref{eq:family}. The three DT-less coefficients~\eqref{eq:dtless} do not appear in these equations. We do this both with the cusp equations alone and with the rung-rule test at discovery of section~\ref{sec:computation}.

Eliminating the fourteen-loop coefficients leaves linear relations on the two parameters. As the neighbourhood grows, the system first gives, at $1{,}276{,}349$ equations on $1{,}387{,}473$ fourteen-loop graphs, the relation
\begin{align}
s_{\rm S}-s_{\rm L}=-\frac54\ , \label{eq:rel1}
\end{align}
and then, at $21{,}364{,}944$ equations on $20{,}991{,}390$ graphs, a second independent one, so that
\begin{align}
s_{\rm L}=-\frac12\ ,\qquad s_{\rm S}=-\frac74\ . \label{eq:params}
\end{align}
Both versions of the system give these values, with rank two in the parameters and no contradiction. Note that a subset of the fourteen-loop equations is sufficient for this, since the correlator satisfies every $14\to13$ cusp equation and thus any subset of complete equations gives necessary conditions on the thirteen-loop coefficients. For this argument there is no need to solve the full fourteen-loop system or even to know that it has a solution.

The same values are obtained many times over: with the cusp equations alone, $4{,}140$ of the relations left after the elimination fix $s_{\rm L}$ directly and $183$ fix $s_{\rm S}$. A second neighbourhood, grown from $64$ members of the large family and sharing only a handful of graphs with the first, gives the same value for the large family's parameter from $2{,}237$ relations, or $175$ with the cusp equations alone.

As a control of the method, at nine and ten loops a published coefficient hidden in the same way is recovered in $20$ of $20$ trials, and a deliberately wrong input is detected.

The families are almost entirely nonzero. In the large family $1{,}208{,}017$ of the $1{,}238{,}161$ coefficients are nonzero, most of them $\pm1/4$ ($1{,}064{,}846$), nearly all the others $\pm1/8$, $\pm3/8$ and $\pm1/2$, while $10{,}157$ are larger, up to $\pm11/8$, and $30{,}144$ vanish. All $64$ coefficients of the small family are nonzero, with values such as $3/2$, $\pm7/4$ and $15/8$. With these values all $18{,}625{,}601$ equations of the two families are satisfied, and the generation step of section~\ref{sec:computation} finds no further graph.

\subsection*{What the values rest on}

The values follow from local fourteen-loop equations constructed only in the two neighbourhoods described above. In these equations the coefficient of every thirteen-loop graph which the computation did not find is assumed to vanish, and such coefficients are looked up $7{,}696{,}569$ times in the local system. The relations obtained in this way share many of their inputs and are thus not independent. An error in an input common to many equations would go undetected by the consistency check if the input entered with proportional weights. The consistency of the system therefore provides only mild evidence.

The light-like limit gives an independent test of one combination of the two parameters, which we describe in section~\ref{sec:lightlike}.

\section{The thirteen-loop correlator}\label{sec:results}

In this section we put together the results of sections~\ref{sec:computation} and~\ref{sec:families}. We describe the checks of the thirteen-loop vector and what they say about its completeness, and then its coefficients, which we compare with those at lower loops.

\subsection{The vector and its checks}\label{sec:checks}

With the parameters~\eqref{eq:params} and the DT-less coefficients~\eqref{eq:dtless}, every coefficient of the generated ansatz is determined. The result has
\begin{align}
696{,}805{,}459 \ \text{nonzero thirteen-loop coefficients}\ , \label{eq:nnz13}
\end{align}
on $48{,}973{,}562$ $d$-graphs. We denote by $\hat c$ the vector of these coefficients, extended by zero to all other thirteen-loop $f$-graphs. We have checked it in four ways.
\begin{itemize}
\item {\em The cusp rule.} $\hat c$ satisfies every $13\to12$ cusp equation. The $3{,}079{,}612{,}746$ equations that we opened hold exactly. In each of the $10{,}174{,}281{,}818$ fibres that a nonzero thirteen-loop graph reaches but that we did not open, the contributions of the graphs found equal the right-hand side. Every fibre of a nonzero twelve-loop graph has been tested in the same way, so in all the remaining equations both sides vanish.
\item {\em The triangle rule.} $\hat c$ satisfies every $13\to12$ triangle equation. We have shrunk every triangle of every nonzero thirteen-loop graph and collapsed every edge of every nonzero twelve-loop graph, which gives $1{,}561{,}669{,}287$ sites, and the equation holds at each of them. At any other site both sides vanish.
\item {\em Lower loops.} Our earlier implementation in Python, which first enumerates the ansatz and then generates and solves all equations, shows that the published coefficients~\cite{Bourjaily:2016evz,He:2024cej,Bourjaily:2025iad} satisfy every cusp, triangle and rung equation from $2\to1$ to $11\to10$. A Python version of the method of section~\ref{sec:computation} reproduces the published vectors at eight to eleven loops, and the implementation used here agrees with it graph by graph.

Starting from eleven loops, our twelve-loop computation reproduces every published nonzero coefficient except the one discussed in appendix~\ref{app:twelve}. No published twelve-loop value enters this computation and the published list of nonzero twelve-loop graphs is used only for the labelling, without restricting the search. In fact, the computation recovers every graph on the list and generates a further $71{,}006{,}325$ graphs, all of which are found to have coefficient zero.
\item {\em The light-like limit.} The companion paper~\cite{Dian:companion} evaluates the seventeen-point light-like limit~\eqref{eq:LLn} of $\hat c$ and, independently, the tree-level amplitude squared, computed from pairs of on-shell diagrams following~\cite{Dian:2021idl}. The two agree at two random kinematic points, each evaluated modulo two primes $p\approx2^{31}$. We discuss below what this tests.
\end{itemize}

\subsection{Completeness}\label{sec:coverage}

The first two checks show that $\hat c$ satisfies all the equations of the two rules, including those which were never generated. This conclusion relies only on the correct generation of the fibres and images, which is tested at lower loops. It does not follow, however, that every $f$-graph with a nonzero coefficient has been found. At twelve loops a direct comparison with the published data was possible, whereas at thirteen loops there are no such data.

Suppose, for example, that a nonzero visible graph has been missed. By the argument of section~\ref{sec:assumptions} at least one of the assumptions (i)--(iii) must then fail, so that there must be nonzero graphs connected to the twelve-loop ones only through triangle equations or not at all, nonzero graphs which cancel in a fibre that was tested and never opened, or nonzero graphs whose $d$-graph has connectivity less than three. For a nonzero DT-less graph there is the further possibility that assumption~(iv) of section~\ref{sec:invisible} fails.

The checks nevertheless restrict what can be missing. Since the coefficients of the correlator and $\hat c$ satisfy the equations of the two rules with the same twelve-loop input, their difference satisfies the homogeneous cusp and triangle equations. In other words, the missing coefficients, together with any errors they induce in $\hat c$, would have to cancel in every cusp equation and in every triangle equation at this loop order. The two families of section~\ref{sec:families} show, however, that the homogeneous equations do have nonzero solutions.

The light-like limit gives a further restriction, independent of the graphical rules, since the limit~\eqref{eq:LLn} of this same difference would also have to vanish in each of the four evaluations.

\subsection{What the light-like limit tests}\label{sec:lightlike}

Let $L_u$ be the seventeen-point light-like limit of the $f$-graph $u$, as evaluated in~\cite{Dian:companion}. The agreement constrains one number at each evaluated point, the sum of the coefficients weighted with the $L_u$. Every one of the $696{,}805{,}459$ nonzero $f$-graphs has a Hamiltonian $17$-cycle, and its $L_u$ is nonzero in at least three of the four evaluations. So a change of any single one of these coefficients would spoil the agreement, unless the change vanishes modulo the primes used. More generally, if $c$ is the correlator, the agreement requires $\sum_u(c_u-\hat c_u)L_u=0$ modulo the prime, in each evaluation. Every planar 3-connected graph with minimum degree at least four on $n\le22$ vertices is Hamiltonian~\cite{Goedgebeur:2024polyhedra}; for $n\le18$ this is confirmed by an exhaustive enumeration with \texttt{plantri}~\cite{Brinkmann2007FastGO} carried out for the companion paper. So a missing graph whose $d$-graph is 3-connected can contribute, although this alone does not guarantee that its limit is nonzero at a given point.

The test has two limitations. It cannot detect a graph whose $d$-graph has no Hamiltonian cycle. Such graphs exist at connectivity one or two, and are excluded here only by assumption~(iii). It also cannot detect cancellations in this sum, among missing graphs, among errors in the coefficients that are present, or between the two.

One such cancellation occurs between the two families. Let
\begin{align}
S_F=\sum_{u\in F} v_u\,L_u \label{eq:Sfamily}
\end{align}
for each family $F$, where the sum runs over all members, including the $30{,}144$ whose final coefficient is zero. Changing the two parameters by $\delta s_{\rm L}$ and $\delta s_{\rm S}$ changes the light-like limit of $\hat c$ by $\delta s_{\rm L}S_{\rm L}+\delta s_{\rm S}S_{\rm S}$. Both $S_{\rm L}$ and $S_{\rm S}$ are nonzero in all four evaluations, but with the normalisation of the kernel vectors of section~\ref{sec:families}, which was fixed before these limits were evaluated,
\begin{align}
S_{\rm L}+S_{\rm S}=0 \label{eq:SLSS}
\end{align}
in all four. The change in the limit is then $(\delta s_{\rm L}-\delta s_{\rm S})\,S_{\rm L}$. With the other coefficients held fixed, the agreement in these four evaluations thus confirms the difference $s_{\rm S}-s_{\rm L}$, which is precisely the relation~\eqref{eq:rel1} obtained first from the local fourteen-loop system. A common shift of both parameters, i.e., a change of the vector along $v_{\rm L}+v_{\rm S}$, is invisible to this test and is fixed by the local fourteen-loop equations alone.

This observation suggests that the light-like limits of the two kernel directions cancel identically, even though one direction is spread over more than a million graphs and the other over just $64$. We have not proved this and do not know why such a cancellation would occur.

We regard the agreement as strong evidence that the vector is complete and correct, rather than as a proof.

\subsection{The coefficients}

Table~\ref{tab:counts} gives the counts at each loop order, which at thirteen loops are known only for the nonzero sector of the computed vector. Since the graphs with vanishing coefficient are not all generated, neither the total number of thirteen-loop $f$-graphs nor the fraction with nonzero coefficient is known.

\begin{table}[t]
\centering
\small
\begin{tabular}{rrrrrr}
\toprule
$\ell$ & $f$-graphs & \multicolumn{2}{c}{nonzero} & values & range \\
 & & $f$-graphs & $d$-graphs & & \\
\midrule
6 & 36 & 26 & 24 & 3 & $[-1,2]$ \\
7 & 220 & 127 & 107 & 3 & $[-1,2]$ \\
8 & 2{,}707 & 1{,}060 & 729 & 8 & $[-5,2]$ \\
9 & 42{,}979 & 10{,}525 & 5{,}661 & 9 & $[-5,2]$ \\
10 & 898{,}353 & 136{,}433 & 51{,}263 & 23 & $[-5,14]$ \\
11 & 22{,}024{,}902 & 2{,}048{,}262 & 489{,}419 & 28 & $[-5,14]$ \\
12 & 619{,}981{,}403 & 35{,}503{,}735 & 4{,}851{,}100 & 68 & $[-42,14]$ \\
\textbf{13} & --- & \textbf{696{,}805{,}459} & \textbf{48{,}973{,}562} & \textbf{82} & $\mathbf{[-42,14]}$ \\
\bottomrule
\end{tabular}
\caption{The number of planar $f$-graphs~\cite{Bourjaily:2025iad} at each loop order, followed by the number of $f$-graphs with nonzero coefficient, of the distinct $d$-graphs underlying them and of the distinct nonzero values, and by the range of the values. The twelve-loop row uses the coefficient $25/8$ of appendix~\ref{app:twelve}, and the dash marks a number that is not known.}
\label{tab:counts}
\end{table}

\subsection*{Values}

All thirteen-loop coefficients are multiples of $1/8$, as at twelve loops~\cite{Bourjaily:2025iad}, and the nonzero coefficients take $82$ distinct values between $-42$ and $14$. The distribution is almost symmetric under $c\to-c$, and very concentrated: the eight values $\pm1/8$, $\pm1/4$, $\pm1/2$ and $\pm1$ account for $97.3\%$ of the nonzero coefficients. Only $0.24\%$ lie outside $[-1,1]$, and only $83$ coefficients lie outside $[-5,5]$. The most frequent values and the large ones are listed in table~\ref{tab:values}, and the full distribution can be read off the data release (appendix~\ref{app:data}).

\begin{table}[t]
\centering
\begin{tabular}{rr@{\hspace{2.5em}}rr@{\hspace{2.5em}}rr}
\toprule
$c$ & number & $c$ & number & $c$ & number\\
\midrule
$-1/8$ & 35{,}721{,}415 & $1/8$ & 35{,}723{,}793 & $-42$ & 1 \\
$-1/4$ & 128{,}194{,}909 & $1/4$ & 128{,}151{,}481 & $-14$ & 15 \\
$-3/8$ & 3{,}084{,}507 & $3/8$ & 3{,}085{,}192 & $-10$ & 11 \\
$-1/2$ & 120{,}527{,}605 & $1/2$ & 120{,}702{,}775 & $-6$ & 3 \\
$-5/8$ & 398{,}455 & $5/8$ & 397{,}797 & $-5$ & 2{,}867 \\
$-3/4$ & 5{,}063{,}302 & $3/4$ & 5{,}069{,}418 & $5$ & 2{,}320 \\
$-1$ & 54{,}336{,}734 & $1$ & 54{,}363{,}996 & $11/2$ & 3 \\
$-3/2$ & 413{,}909 & $3/2$ & 354{,}893 & $6$ & 1 \\
$-2$ & 289{,}899 & $2$ & 290{,}535 & $14$ & 49 \\
\bottomrule
\end{tabular}
\caption{The number of thirteen-loop $f$-graphs with coefficient $c$, for every value carried by more than $250{,}000$ $f$-graphs (left and centre) and for every value with $|c|\ge5$ (right).}
\label{tab:values}
\end{table}

Fourteen values are new at thirteen loops, among them $-6$, $-19/4$, $11/2$ and $6$; every value of the corrected twelve-loop vector appears again. In~\cite{Bourjaily:2025iad} it was noted that ``for $\ell=8,9$ no coefficient lies within $(-2,-5)$, for $\ell=10,11$ none between $(5,14)$, and for $\ell=12$ none within $(-14,-42)$''. At thirteen loops the interval $(-42,-14)$ is still empty, while $(5,14)$ contains $11/2$ (three $f$-graphs) and $6$ (one), and $(-14,-5)$ contains $-10$ (eleven) and $-6$ (three). At twelve loops $(5,14)$ contained only the coefficient that we correct to $25/8$ in appendix~\ref{app:twelve}, and $(-14,-5)$ a single $-10$.

\subsection*{The anti-prism tower}

At the even loop orders up to twelve the largest coefficient in absolute value is that of the anti-prism, $A_m=(-1)^{m-1}C_{m-3}$ at $2m$ points, with $C_k$ the Catalan numbers (section~\ref{sec:fishnets})~\cite{Bourjaily:2016evz,He:2024cej,Bourjaily:2025iad}. Although there is no anti-prism at thirteen loops, since $n=17$ is odd, the anti-prism value of the previous loop order reappears just as at lower odd loop orders. In fact the value $-42=A_8$ of the sixteen-point anti-prism occurs precisely once. Its $f$-graph has exactly one configuration of the rung rule~\eqref{eq:rungrule}, and removing it gives the sixteen-point anti-prism itself. Conversely, the sixteen-point anti-prism, whose automorphism group has order $32$, has exactly one rung-rule pre-image up to isomorphism. So the only $-42$ at thirteen loops is the anti-prism's value carried up by the rung rule. We compute the coefficient of the eighteen-point anti-prism, at fourteen loops, in section~\ref{sec:catalan}.

\section{Polygon-framed fishnets at thirteen loops}\label{sec:fishnets}

It is natural to ask how far the pattern observed for the anti-prisms extends to polygon-framed fishnets. On testing the generalised Catalan conjecture of~\cite{Bourjaily:2025iad} against the thirteen-loop data we find one $f$-graph for which it fails.

\subsection{The conjecture}

Let $A_m$ be the coefficient of the $2m$-point anti-prism. The Catalan conjecture of~\cite{Bourjaily:2016evz} states that
\begin{align}
A_m = (-1)^{m-1}C_{m-3} = (-1)^{m-1}\frac{1}{m-2}\binom{2(m-3)}{m-3}\ , \label{eq:Am}
\end{align}
where $C_k$ is the $k$-th Catalan number, so that $A_3,\ldots,A_8=1,-1,2,-5,14,-42$. It was confirmed at sixteen points in~\cite{He:2024cej,Bourjaily:2025iad}, and in section~\ref{sec:catalan} we find the predicted value at eighteen points.

In~\cite{Bourjaily:2025iad} the conjecture was generalised to {\em polygon-framed fishnets}. View the $2m$-point anti-prism as an $m$-gon frame with a strand along each short diagonal $(i,i{+}2)$; these strands carry no numerator. We call the other diagonals {\em long}. A polygon-framed fishnet is obtained from the anti-prism by adding threads along diagonals of the $m$-gon, short or long, where a thread is ``a sequence of denominators along a diagonal direction of the $m$-gon, together with a numerator connecting the endpoints of the diagonal''. Threads are required to ``intersect normally (not tangentially) at a valency-4 vertex, and all threads along the same diagonal direction must lie in parallel''~\cite{Bourjaily:2025iad}. The conjecture is that ``the coefficient of any polygon-framed fishnet is given by the product of $A_p$'s for each of its `faces' (each $p$-gon tile) excluding the outer polygon frame''~\cite{Bourjaily:2025iad},
\begin{align}
\text{generalised Catalan conjecture:}\qquad c(f) = \prod_{\text{$p$-gon tiles of $f$}} A_p\ , \label{eq:GCC}
\end{align}
and it was stated to hold to all loops, on the evidence of the complete data up to twelve loops.

\subsection{The census}

We construct the polygon-framed fishnets from the frame size $m$ and the number of threads added on each diagonal. For $m=4$ the short strands lie two by two on the two diagonals of the square. Threads on the same diagonal run side by side, and a thread crosses each strand or thread on a crossing diagonal exactly once, at a new four-valent vertex. To check that this is the construction of~\cite{Bourjaily:2025iad}, we have read all $18$ fishnets drawn there back as $f$-graphs.%
\footnote{The anti-prisms with $m=4,5,6$, the two threading examples, the nine examples with coefficients up to twelve loops, and the four predictions at fourteen and thirty-seven loops. The octahedron, $m=3$, has no diagonals.}
In each case our construction agrees with the drawing and gives the coefficient predicted there. The example shown there as not being a fishnet, with numerators on two crossing long diagonals, is also excluded by this construction. Note that this example is different from the thirty-seven-loop prediction of~\cite{Bourjaily:2025iad}, which is an $18$-gon with threads on the long diagonals $(2,11)$ and $(6,14)$. These cross, and thus crossing long threads are indeed meant to be included in the conjecture.

Up to thirteen loops there are $124$ admissible thread multiplicities, with $m=4,\ldots,8$, and they give $30$ distinct $f$-graphs. None contains three pairwise crossing diagonals, so the order of the crossings along every thread is fixed by the frame and each choice gives exactly one $f$-graph. Comparing with the coefficients of~\cite{Bourjaily:2025iad} up to twelve loops and with ours at thirteen, we find:
\begin{itemize}
\item all $26$ fishnets with $m\ge4$ and $\ell\le12$ satisfy~\eqref{eq:GCC}, as does the octahedron, confirming the observation of~\cite{Bourjaily:2025iad}. Examples of the coefficients at these orders are $A_8=-42$, $A_6A_5=-10$, $A_7A_4=-14$ and $A_5^2A_4=-4$;
\item of the four fishnets with $\ell=13$, three satisfy~\eqref{eq:GCC}, with coefficients $A_6A_4^3=5$, $A_5A_4^4=2$ and $A_5^2A_4^2=4$, and one does not.
\end{itemize}

\subsection{The exception}

\begin{figure}[t]
\centering
\includegraphics[width=0.95\textwidth]{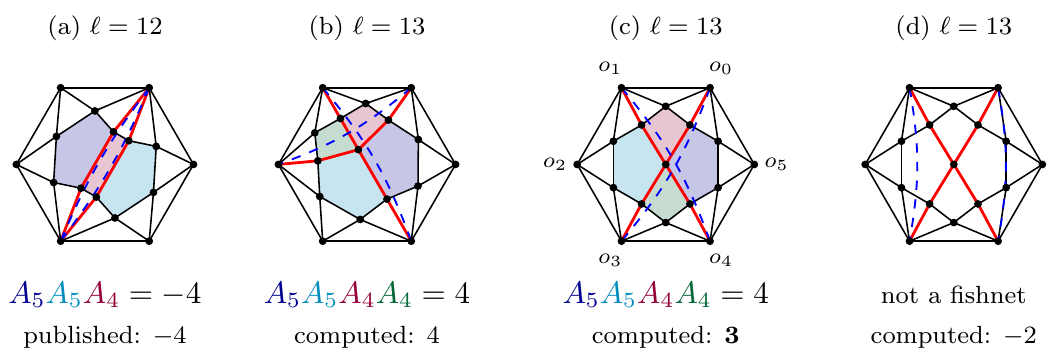}
\caption{Hexagon-framed fishnets in panels (a)--(c). The added threads are drawn in red and the numerator edges in dashed blue lines. The shaded tiles give the factors $A_p$ indicated below each graph. Panels (a) and (b) satisfy the generalised Catalan conjecture. Notice that (b) and (c) give the same product, yet the coefficient of $G$ in (c) is $3$ instead of the predicted $4$. The graph in (d), obtained by taking the other numerator on the same $d$-graph as in (c), has coefficient $-2$ and is not a fishnet.}
\label{fig:exception}
\end{figure}

The exception $G$ is obtained from the twelve-point anti-prism by adding one thread along each of the two long diagonals $(0,3)$ and $(1,4)$ of the hexagon, which cross (figure~\ref{fig:exception}, panel (c)). Each long thread crosses two of the short strands and the other long thread, so $G$ has $12+5=17$ vertices and thirteen loops. Its numerator is $x^2_{o_0o_3}x^2_{o_1o_4}$, where $o_i$ are the frame vertices, and $|\Aut(G)|=4$. Inside the frame it has sixteen triangles, two squares and two pentagons, so~\eqref{eq:GCC} predicts $A_3^{16}A_4^2A_5^2=4$. We find
\begin{align}
c(G) = 3 \ \neq\ 4 = A_5^2A_4^2 \ .\label{eq:exception}
\end{align}
Notice that $G$ is the first fishnet with two crossing long threads. Indeed, up to $m=5$ every diagonal is short, and such a fishnet therefore requires $m\ge6$. Each of the two threads crosses at least the two short strands cutting off its endpoints and the threads also cross each other, so that the graph has at least $2m+5\ge17$ points. Thus no such fishnet exists at twelve loops or fewer, and~\eqref{eq:GCC} had not been tested in this case.

It is instructive to compare the closest configurations tested (figure~\ref{fig:exception}, panels (a) and (b)). Threading the same long diagonal twice gives a twelve-loop graph with coefficient $A_5^2A_4=-4$, while one long thread together with a doubled short thread gives a thirteen-loop graph with coefficient $4$, and both satisfy~\eqref{eq:GCC}. The $d$-graph of $G$ also admits a second numerator, $x^2_{o_0o_4}x^2_{o_1o_3}$, for which the resulting $f$-graph is not a fishnet and has coefficient $-2$.

\subsection*{Determining the coefficient from the cusp rule}

The value $c(G)=3$ follows from fifteen cusp equations, given in table~\ref{tab:fishneteqs} of appendix~\ref{app:fishnet}. Their combination with coefficients $\pm1$ eliminates every thirteen-loop coefficient except $c(G)$, and gives
\begin{align}
c(G)=-\frac12-(-2)+\frac32=3\ , \label{eq:Gvalue}
\end{align}
where $-\frac12$, $-2$ and $\frac32$ are the coefficients of three twelve-loop $f$-graphs published in~\cite{Bourjaily:2025iad}, none of which is the one corrected in appendix~\ref{app:twelve}. So $c(G)$ does not depend on our thirteen-loop vector or on the assumptions of section~\ref{sec:assumptions}, and no change of other thirteen-loop coefficients can restore the value $4$.

To see how the elimination works, consider the first of the fifteen equations. The sixteen double triangles of $G$ fall into four orbits under its automorphism group, and a representative of each of the four orbits pinches to a non-planar twelve-loop image and thus gives a homogeneous cusp equation. The smallest of these equations has four members, all of weight one,
\begin{align}
c(G)+c(A)+c(B)+c(Z)=0\ . \label{eq:Geq}
\end{align}
The other fourteen equations fix $c(A)=-2$, $c(B)=-1$ and $c(Z)=0$ in the same way. Eleven of them also have non-planar images, and the right-hand sides of the remaining three are the coefficients in~\eqref{eq:Gvalue}.

The counterexample is thus conditional on only three things, namely the cusp rule at $13\to12$ (including the vanishing of the right-hand side for non-planar images), the three published twelve-loop coefficients and our reading of the definition of polygon-framed fishnets, which the authors' drawings confirm. The fifteen fibres include all planar pre-images, irrespective of their connectivity, and were generated by two different algorithms of our code which agree member by member.

There is also a check of a different kind. Since the light-like limit of $G$ is nonzero in all four evaluations of section~\ref{sec:lightlike}, changing $c(G)$ alone from $3$ to $4$ would spoil the agreement with the tree-level amplitude squared.

It would be interesting to know whether a corrected form of~\eqref{eq:GCC} exists, for instance one in which tiles that meet at the crossing of two long threads contribute differently. The single counterexample is not enough to decide this, and data at higher loops would contain further fishnets with crossing long threads.

\definecolor{sgA}{rgb}{0.95,0.55,0.20}
\definecolor{sgB}{rgb}{0.90,0.45,0.70}
\definecolor{sgC}{rgb}{0.55,0.78,0.35}
\definecolor{sgD}{rgb}{0.75,0.55,0.85}
\definecolor{sgE}{rgb}{0.95,0.80,0.30}
\definecolor{sgOdd}{rgb}{0.55,0.55,0.55}
\definecolor{sgEven}{rgb}{0.85,0.85,0.85}
\tikzset{vtx/.style={circle,fill=black,inner sep=0.75pt},
  cuta/.style={circle,fill=red,draw=red,inner sep=1.3pt},
  cutb/.style={circle,fill=white,draw=red,line width=0.7pt,inner sep=1.1pt}}
\newcommand{\figapsystem}{%
\begin{tabular}{@{}c@{\;}c@{\;}c@{\;}c@{\;}c@{\;}c@{\;}c@{\;}c@{\;}c@{\;}c@{}}
\begin{tikzpicture}[baseline={(0,0)},scale=0.98]
\draw[sgA,line width=2.6pt,line cap=round] (0.173,0.533)--(0.809,0.588);
\draw[sgA,line width=2.6pt,line cap=round] (0.809,0.588)--(0.560,0.000);
\draw[sgA,line width=2.6pt,line cap=round] (0.560,0.000)--(0.809,-0.588);
\draw[sgA,line width=2.6pt,line cap=round] (0.809,-0.588)--(0.173,-0.533);
\draw[sgA,line width=2.6pt,line cap=round] (0.173,-0.533)--(-0.309,-0.951);
\draw[sgA,line width=2.6pt,line cap=round] (-0.309,-0.951)--(-0.453,-0.329);
\draw[sgA,line width=2.6pt,line cap=round] (-0.453,-0.329)--(-1.000,-0.000);
\draw[sgA,line width=2.6pt,line cap=round] (-1.000,-0.000)--(-0.453,0.329);
\draw[sgA,line width=2.6pt,line cap=round] (-0.453,0.329)--(-0.309,0.951);
\draw[den] (-0.309,0.951)--(0.173,0.533);
\draw[den] (-0.309,0.951)--(0.809,0.588);
\draw[den] (0.173,0.533)--(0.809,0.588);
\draw[den] (0.173,0.533)--(0.560,0.000);
\draw[den] (0.809,0.588)--(0.560,0.000);
\draw[den] (0.809,0.588)--(0.809,-0.588);
\draw[den] (0.560,0.000)--(0.809,-0.588);
\draw[den] (0.560,0.000)--(0.173,-0.533);
\draw[den] (0.809,-0.588)--(0.173,-0.533);
\draw[den] (0.809,-0.588)--(-0.309,-0.951);
\draw[den] (0.173,-0.533)--(-0.309,-0.951);
\draw[den] (0.173,-0.533)--(-0.453,-0.329);
\draw[den] (-0.309,-0.951)--(-0.453,-0.329);
\draw[den] (-0.309,-0.951)--(-1.000,-0.000);
\draw[den] (-0.453,-0.329)--(-1.000,-0.000);
\draw[den] (-0.453,-0.329)--(-0.453,0.329);
\draw[den] (-1.000,-0.000)--(-0.453,0.329);
\draw[den] (-1.000,-0.000)--(-0.309,0.951);
\draw[den] (-0.453,0.329)--(-0.309,0.951);
\draw[den] (-0.453,0.329)--(0.173,0.533);
\node[cuta] at (-0.309,0.951) {};
\node[cutb] at (0.173,0.533) {};
\node[vtx] at (0.809,0.588) {};
\node[vtx] at (0.560,0.000) {};
\node[vtx] at (0.809,-0.588) {};
\node[vtx] at (0.173,-0.533) {};
\node[vtx] at (-0.309,-0.951) {};
\node[vtx] at (-0.453,-0.329) {};
\node[vtx] at (-1.000,-0.000) {};
\node[vtx] at (-0.453,0.329) {};
\node[lab,left] at (-0.315,0.970) {$a$};
\node[lab] at (0.121,0.371) {$b$};
\end{tikzpicture} &
$+$ &
\begin{tikzpicture}[baseline={(0,0)},scale=0.98]
\draw[sgA,line width=2.6pt,line cap=round] (0.173,0.533)--(0.809,0.588);
\draw[sgA,line width=2.6pt,line cap=round] (0.809,0.588)--(0.560,0.000);
\draw[sgA,line width=2.6pt,line cap=round] (0.560,0.000)--(0.809,-0.588);
\draw[sgB,line width=2.6pt,line cap=round] (0.809,-0.588)--(0.173,-0.533);
\draw[sgB,line width=2.6pt,line cap=round] (0.173,-0.533)--(-0.309,-0.951);
\draw[sgB,line width=2.6pt,line cap=round] (-0.309,-0.951)--(-0.453,-0.329);
\draw[sgC,line width=2.6pt,line cap=round] (-0.453,-0.329)--(-1.000,-0.000);
\draw[sgC,line width=2.6pt,line cap=round] (-1.000,-0.000)--(-0.453,0.329);
\draw[sgC,line width=2.6pt,line cap=round] (-0.453,0.329)--(-0.309,0.951);
\draw[den] (-0.309,0.951)--(0.173,0.533);
\draw[den] (-0.309,0.951)--(0.809,0.588);
\draw[den] (0.173,0.533)--(0.809,0.588);
\draw[den] (0.173,0.533)--(0.560,0.000);
\draw[den] (0.809,0.588)--(0.560,0.000);
\draw[den] (0.809,0.588)--(0.809,-0.588);
\draw[den] (0.560,0.000)--(0.809,-0.588);
\draw[den] (0.560,0.000)--(0.173,-0.533);
\draw[den] (0.809,-0.588)--(0.173,-0.533);
\draw[den] (0.809,-0.588)--(-0.309,-0.951);
\draw[den] (0.173,-0.533)--(-0.309,-0.951);
\draw[den] (0.173,-0.533)--(-0.453,-0.329);
\draw[den] (-0.309,-0.951)--(-0.453,-0.329);
\draw[den] (-0.309,-0.951)--(-1.000,-0.000);
\draw[den] (-0.453,-0.329)--(-1.000,-0.000);
\draw[den] (-0.453,-0.329)--(-0.453,0.329);
\draw[den] (-1.000,-0.000)--(-0.453,0.329);
\draw[den] (-1.000,-0.000)--(-0.309,0.951);
\draw[den] (-0.453,0.329)--(-0.309,0.951);
\draw[den] (-0.453,0.329)--(0.173,0.533);
\draw[den,rounded corners=2pt] (-0.309,0.951)--(-0.362,1.113) arc[start angle=108.00,end angle=-36.00,radius=1.170]--(0.809,-0.588);
\draw[den] (0.173,0.533)--(-0.453,-0.329);
\draw[num] (-0.309,0.951)--(-0.453,-0.329);
\draw[num] (0.173,0.533)--(0.809,-0.588);
\node[cuta] at (-0.309,0.951) {};
\node[cutb] at (0.173,0.533) {};
\node[vtx] at (0.809,0.588) {};
\node[vtx] at (0.560,0.000) {};
\node[cuta] at (0.809,-0.588) {};
\node[vtx] at (0.173,-0.533) {};
\node[vtx] at (-0.309,-0.951) {};
\node[cutb] at (-0.453,-0.329) {};
\node[vtx] at (-1.000,-0.000) {};
\node[vtx] at (-0.453,0.329) {};
\end{tikzpicture} &
$+\,2$ &
\begin{tikzpicture}[baseline={(0,0)},scale=0.98]
\draw[sgA,line width=2.6pt,line cap=round] (0.173,0.533)--(0.809,0.588);
\draw[sgA,line width=2.6pt,line cap=round] (0.809,0.588)--(0.560,0.000);
\draw[sgA,line width=2.6pt,line cap=round] (0.560,0.000)--(0.809,-0.588);
\draw[sgB,line width=2.6pt,line cap=round] (0.809,-0.588)--(0.173,-0.533);
\draw[sgC,line width=2.6pt,line cap=round] (0.173,-0.533)--(-0.309,-0.951);
\draw[sgC,line width=2.6pt,line cap=round] (-0.309,-0.951)--(-0.453,-0.329);
\draw[sgC,line width=2.6pt,line cap=round] (-0.453,-0.329)--(-1.000,-0.000);
\draw[sgC,line width=2.6pt,line cap=round] (-1.000,-0.000)--(-0.453,0.329);
\draw[sgC,line width=2.6pt,line cap=round] (-0.453,0.329)--(-0.309,0.951);
\draw[den] (-0.309,0.951)--(0.173,0.533);
\draw[den] (-0.309,0.951)--(0.809,0.588);
\draw[den] (0.173,0.533)--(0.809,0.588);
\draw[den] (0.173,0.533)--(0.560,0.000);
\draw[den] (0.809,0.588)--(0.560,0.000);
\draw[den] (0.809,0.588)--(0.809,-0.588);
\draw[den] (0.560,0.000)--(0.809,-0.588);
\draw[den] (0.560,0.000)--(0.173,-0.533);
\draw[den] (0.809,-0.588)--(0.173,-0.533);
\draw[den] (0.809,-0.588)--(-0.309,-0.951);
\draw[den] (0.173,-0.533)--(-0.309,-0.951);
\draw[den] (0.173,-0.533)--(-0.453,-0.329);
\draw[den] (-0.309,-0.951)--(-0.453,-0.329);
\draw[den] (-0.309,-0.951)--(-1.000,-0.000);
\draw[den] (-0.453,-0.329)--(-1.000,-0.000);
\draw[den] (-0.453,-0.329)--(-0.453,0.329);
\draw[den] (-1.000,-0.000)--(-0.453,0.329);
\draw[den] (-1.000,-0.000)--(-0.309,0.951);
\draw[den] (-0.453,0.329)--(-0.309,0.951);
\draw[den] (-0.453,0.329)--(0.173,0.533);
\draw[den,rounded corners=2pt] (-0.309,0.951)--(-0.362,1.113) arc[start angle=108.00,end angle=-36.00,radius=1.170]--(0.809,-0.588);
\draw[den] (0.173,0.533)--(0.173,-0.533);
\draw[num] (-0.309,0.951)--(0.173,-0.533);
\draw[num] (0.173,0.533)--(0.809,-0.588);
\node[cuta] at (-0.309,0.951) {};
\node[cutb] at (0.173,0.533) {};
\node[vtx] at (0.809,0.588) {};
\node[vtx] at (0.560,0.000) {};
\node[cuta] at (0.809,-0.588) {};
\node[cutb] at (0.173,-0.533) {};
\node[vtx] at (-0.309,-0.951) {};
\node[vtx] at (-0.453,-0.329) {};
\node[vtx] at (-1.000,-0.000) {};
\node[vtx] at (-0.453,0.329) {};
\end{tikzpicture} &
$+$ &
\begin{tikzpicture}[baseline={(0,0)},scale=0.98]
\draw[sgOdd,line width=2.6pt,line cap=round] (0.173,0.533)--(0.809,0.588);
\draw[sgOdd,line width=2.6pt,line cap=round] (0.809,0.588)--(0.560,0.000);
\draw[sgOdd,line width=2.6pt,line cap=round] (0.560,0.000)--(0.809,-0.588);
\draw[sgOdd,line width=2.6pt,line cap=round] (0.809,-0.588)--(0.173,-0.533);
\draw[sgEven,line width=2.6pt,line cap=round] (0.173,-0.533)--(-0.309,-0.951);
\draw[sgOdd,line width=2.6pt,line cap=round] (-0.309,-0.951)--(-0.453,-0.329);
\draw[sgOdd,line width=2.6pt,line cap=round] (-0.453,-0.329)--(-1.000,-0.000);
\draw[sgOdd,line width=2.6pt,line cap=round] (-1.000,-0.000)--(-0.453,0.329);
\draw[sgOdd,line width=2.6pt,line cap=round] (-0.453,0.329)--(-0.309,0.951);
\draw[den] (-0.309,0.951)--(0.173,0.533);
\draw[den] (-0.309,0.951)--(0.809,0.588);
\draw[den] (0.173,0.533)--(0.809,0.588);
\draw[den] (0.173,0.533)--(0.560,0.000);
\draw[den] (0.809,0.588)--(0.560,0.000);
\draw[den] (0.809,0.588)--(0.809,-0.588);
\draw[den] (0.560,0.000)--(0.809,-0.588);
\draw[den] (0.560,0.000)--(0.173,-0.533);
\draw[den] (0.809,-0.588)--(0.173,-0.533);
\draw[den] (0.809,-0.588)--(-0.309,-0.951);
\draw[den] (0.173,-0.533)--(-0.309,-0.951);
\draw[den] (0.173,-0.533)--(-0.453,-0.329);
\draw[den] (-0.309,-0.951)--(-0.453,-0.329);
\draw[den] (-0.309,-0.951)--(-1.000,-0.000);
\draw[den] (-0.453,-0.329)--(-1.000,-0.000);
\draw[den] (-0.453,-0.329)--(-0.453,0.329);
\draw[den] (-1.000,-0.000)--(-0.453,0.329);
\draw[den] (-1.000,-0.000)--(-0.309,0.951);
\draw[den] (-0.453,0.329)--(-0.309,0.951);
\draw[den] (-0.453,0.329)--(0.173,0.533);
\draw[den,rounded corners=2pt] (-0.309,0.951)--(-0.362,1.113) arc[start angle=108.00,end angle=-108.00,radius=1.170]--(-0.309,-0.951);
\draw[den] (0.173,0.533)--(0.173,-0.533);
\draw[num] (-0.309,0.951)--(0.173,-0.533);
\draw[num] (0.173,0.533)--(-0.309,-0.951);
\node[cuta] at (-0.309,0.951) {};
\node[cutb] at (0.173,0.533) {};
\node[vtx] at (0.809,0.588) {};
\node[vtx] at (0.560,0.000) {};
\node[vtx] at (0.809,-0.588) {};
\node[cutb] at (0.173,-0.533) {};
\node[cuta] at (-0.309,-0.951) {};
\node[vtx] at (-0.453,-0.329) {};
\node[vtx] at (-1.000,-0.000) {};
\node[vtx] at (-0.453,0.329) {};
\end{tikzpicture} &
$+$ &
\begin{tikzpicture}[baseline={(0,0)},scale=0.98]
\draw[sgA,line width=2.6pt,line cap=round] (0.173,0.533)--(0.809,0.588);
\draw[sgA,line width=2.6pt,line cap=round] (0.809,0.588)--(0.560,0.000);
\draw[sgA,line width=2.6pt,line cap=round] (0.560,0.000)--(0.809,-0.588);
\draw[sgB,line width=2.6pt,line cap=round] (0.809,-0.588)--(0.173,-0.533);
\draw[sgC,line width=2.6pt,line cap=round] (0.173,-0.533)--(-0.309,-0.951);
\draw[sgD,line width=2.6pt,line cap=round] (-0.309,-0.951)--(-0.453,-0.329);
\draw[sgE,line width=2.6pt,line cap=round] (-0.453,-0.329)--(-1.000,-0.000);
\draw[sgE,line width=2.6pt,line cap=round] (-1.000,-0.000)--(-0.453,0.329);
\draw[sgE,line width=2.6pt,line cap=round] (-0.453,0.329)--(-0.309,0.951);
\draw[den] (-0.309,0.951)--(0.173,0.533);
\draw[den] (-0.309,0.951)--(0.809,0.588);
\draw[den] (0.173,0.533)--(0.809,0.588);
\draw[den] (0.173,0.533)--(0.560,0.000);
\draw[den] (0.809,0.588)--(0.560,0.000);
\draw[den] (0.809,0.588)--(0.809,-0.588);
\draw[den] (0.560,0.000)--(0.809,-0.588);
\draw[den] (0.560,0.000)--(0.173,-0.533);
\draw[den] (0.809,-0.588)--(0.173,-0.533);
\draw[den] (0.809,-0.588)--(-0.309,-0.951);
\draw[den] (0.173,-0.533)--(-0.309,-0.951);
\draw[den] (0.173,-0.533)--(-0.453,-0.329);
\draw[den] (-0.309,-0.951)--(-0.453,-0.329);
\draw[den] (-0.309,-0.951)--(-1.000,-0.000);
\draw[den] (-0.453,-0.329)--(-1.000,-0.000);
\draw[den] (-0.453,-0.329)--(-0.453,0.329);
\draw[den] (-1.000,-0.000)--(-0.453,0.329);
\draw[den] (-1.000,-0.000)--(-0.309,0.951);
\draw[den] (-0.453,0.329)--(-0.309,0.951);
\draw[den] (-0.453,0.329)--(0.173,0.533);
\draw[den,rounded corners=2pt] (-0.309,0.951)--(-0.362,1.113) arc[start angle=108.00,end angle=-36.00,radius=1.170]--(0.809,-0.588);
\draw[den,rounded corners=2pt] (-0.309,0.951)--(-0.414,1.274) arc[start angle=108.00,end angle=-108.00,radius=1.340]--(-0.309,-0.951);
\draw[den] (0.173,0.533)--(-0.453,-0.329);
\draw[den] (0.173,0.533)--(0.173,-0.533);
\draw[num] (-0.309,0.951)--(-0.453,-0.329);
\draw[num] (-0.309,0.951)--(0.173,-0.533);
\draw[num] (0.173,0.533)--(0.809,-0.588);
\draw[num] (0.173,0.533)--(-0.309,-0.951);
\node[cuta] at (-0.309,0.951) {};
\node[cutb] at (0.173,0.533) {};
\node[vtx] at (0.809,0.588) {};
\node[vtx] at (0.560,0.000) {};
\node[cuta] at (0.809,-0.588) {};
\node[cutb] at (0.173,-0.533) {};
\node[cuta] at (-0.309,-0.951) {};
\node[cutb] at (-0.453,-0.329) {};
\node[vtx] at (-1.000,-0.000) {};
\node[vtx] at (-0.453,0.329) {};
\end{tikzpicture} &
$=\;0$\\[2pt]
{\footnotesize $\textcolor{sgA}{A_{5}}=2$} &  & {\footnotesize $\textcolor{sgA}{A_{3}}\textcolor{sgB}{A_{4}}\textcolor{sgC}{A_{3}}=-1$} &  & {\footnotesize $\textcolor{sgA}{A_{3}}\textcolor{sgB}{A_{3}}\textcolor{sgC}{A_{4}}=-1$} &  & {\footnotesize $0$} &  & {\footnotesize $\textcolor{sgA}{A_{3}}\textcolor{sgB}{A_{3}}\textcolor{sgC}{A_{3}}\textcolor{sgD}{A_{3}}\textcolor{sgE}{A_{3}}=1$} & 
\end{tabular}}
\newcommand{\figapcontract}{%
\begin{tabular}{@{}c@{\;}c@{\;}c@{\;}c@{\;}c@{\;}c@{\;}c@{}}
\begin{tikzpicture}[baseline={(0,0)},scale=1.05]
\draw[sgA,line width=2.6pt,line cap=round] (0.173,0.533)--(0.809,0.588);
\draw[sgA,line width=2.6pt,line cap=round] (0.809,0.588)--(0.560,0.000);
\draw[sgA,line width=2.6pt,line cap=round] (0.560,0.000)--(0.809,-0.588);
\draw[sgB,line width=2.6pt,line cap=round] (0.809,-0.588)--(0.173,-0.533);
\draw[sgB,line width=2.6pt,line cap=round] (0.173,-0.533)--(-0.309,-0.951);
\draw[sgB,line width=2.6pt,line cap=round] (-0.309,-0.951)--(-0.453,-0.329);
\draw[sgC,line width=2.6pt,line cap=round] (-0.453,-0.329)--(-1.000,-0.000);
\draw[sgC,line width=2.6pt,line cap=round] (-1.000,-0.000)--(-0.453,0.329);
\draw[sgC,line width=2.6pt,line cap=round] (-0.453,0.329)--(-0.309,0.951);
\draw[den] (-0.309,0.951)--(0.173,0.533);
\draw[den] (-0.309,0.951)--(0.809,0.588);
\draw[den] (0.173,0.533)--(0.809,0.588);
\draw[den] (0.173,0.533)--(0.560,0.000);
\draw[den] (0.809,0.588)--(0.560,0.000);
\draw[den] (0.809,0.588)--(0.809,-0.588);
\draw[den] (0.560,0.000)--(0.809,-0.588);
\draw[den] (0.560,0.000)--(0.173,-0.533);
\draw[den] (0.809,-0.588)--(0.173,-0.533);
\draw[den] (0.809,-0.588)--(-0.309,-0.951);
\draw[den] (0.173,-0.533)--(-0.309,-0.951);
\draw[den] (0.173,-0.533)--(-0.453,-0.329);
\draw[den] (-0.309,-0.951)--(-0.453,-0.329);
\draw[den] (-0.309,-0.951)--(-1.000,-0.000);
\draw[den] (-0.453,-0.329)--(-1.000,-0.000);
\draw[den] (-0.453,-0.329)--(-0.453,0.329);
\draw[den] (-1.000,-0.000)--(-0.453,0.329);
\draw[den] (-1.000,-0.000)--(-0.309,0.951);
\draw[den] (-0.453,0.329)--(-0.309,0.951);
\draw[den] (-0.453,0.329)--(0.173,0.533);
\draw[den,rounded corners=2pt] (-0.309,0.951)--(-0.362,1.113) arc[start angle=108.00,end angle=-36.00,radius=1.170]--(0.809,-0.588);
\draw[den] (0.173,0.533)--(-0.453,-0.329);
\draw[num] (-0.309,0.951)--(-0.453,-0.329);
\draw[num] (0.173,0.533)--(0.809,-0.588);
\node[cuta] at (-0.309,0.951) {};
\node[cutb] at (0.173,0.533) {};
\node[vtx] at (0.809,0.588) {};
\node[vtx] at (0.560,0.000) {};
\node[cuta] at (0.809,-0.588) {};
\node[vtx] at (0.173,-0.533) {};
\node[vtx] at (-0.309,-0.951) {};
\node[cutb] at (-0.453,-0.329) {};
\node[vtx] at (-1.000,-0.000) {};
\node[vtx] at (-0.453,0.329) {};
\node[lab,left] at (-0.315,0.970) {$a$};
\node[lab] at (0.121,0.371) {$b$};
\end{tikzpicture} &
$\longrightarrow$ &
\begin{tikzpicture}[baseline={(0,0)},scale=0.95]
\draw[sgA,line width=2.6pt,line cap=round] (-0.500,0.866)--(0.173,0.300);
\draw[sgA,line width=2.6pt,line cap=round] (0.173,0.300)--(1.000,0.000);
\draw[sgA,line width=2.6pt,line cap=round] (1.000,0.000)--(0.173,-0.300);
\draw[sgA,line width=2.6pt,line cap=round] (0.173,-0.300)--(-0.500,-0.866);
\draw[sgA,line width=2.6pt,line cap=round] (-0.500,-0.866)--(-0.346,-0.000);
\draw[sgA,line width=2.6pt,line cap=round] (-0.346,-0.000)--(-0.500,0.866);
\draw[den] (-0.500,0.866)--(0.173,0.300);
\draw[den] (-0.500,0.866)--(1.000,0.000);
\draw[den] (0.173,0.300)--(1.000,0.000);
\draw[den] (0.173,0.300)--(0.173,-0.300);
\draw[den] (1.000,0.000)--(0.173,-0.300);
\draw[den] (1.000,0.000)--(-0.500,-0.866);
\draw[den] (0.173,-0.300)--(-0.500,-0.866);
\draw[den] (0.173,-0.300)--(-0.346,-0.000);
\draw[den] (-0.500,-0.866)--(-0.346,-0.000);
\draw[den] (-0.500,-0.866)--(-0.500,0.866);
\draw[den] (-0.346,-0.000)--(-0.500,0.866);
\draw[den] (-0.346,-0.000)--(0.173,0.300);
\node[vtx] at (-0.500,0.866) {};
\node[vtx] at (0.173,0.300) {};
\node[vtx] at (1.000,0.000) {};
\node[vtx] at (0.173,-0.300) {};
\node[vtx] at (-0.500,-0.866) {};
\node[vtx] at (-0.346,-0.000) {};
\end{tikzpicture} &
$\times$ &
\begin{tikzpicture}[baseline={(0,0)},scale=0.95]
\draw[sgB,line width=2.6pt,line cap=round] (-0.383,0.924)--(0.187,0.452);
\draw[sgB,line width=2.6pt,line cap=round] (0.187,0.452)--(0.924,0.383);
\draw[sgB,line width=2.6pt,line cap=round] (0.924,0.383)--(0.452,-0.187);
\draw[sgB,line width=2.6pt,line cap=round] (0.452,-0.187)--(0.383,-0.924);
\draw[sgB,line width=2.6pt,line cap=round] (0.383,-0.924)--(-0.187,-0.452);
\draw[sgB,line width=2.6pt,line cap=round] (-0.187,-0.452)--(-0.924,-0.383);
\draw[sgB,line width=2.6pt,line cap=round] (-0.924,-0.383)--(-0.452,0.187);
\draw[sgB,line width=2.6pt,line cap=round] (-0.452,0.187)--(-0.383,0.924);
\draw[den] (-0.383,0.924)--(0.187,0.452);
\draw[den] (-0.383,0.924)--(0.924,0.383);
\draw[den] (0.187,0.452)--(0.924,0.383);
\draw[den] (0.187,0.452)--(0.452,-0.187);
\draw[den] (0.924,0.383)--(0.452,-0.187);
\draw[den] (0.924,0.383)--(0.383,-0.924);
\draw[den] (0.452,-0.187)--(0.383,-0.924);
\draw[den] (0.452,-0.187)--(-0.187,-0.452);
\draw[den] (0.383,-0.924)--(-0.187,-0.452);
\draw[den] (0.383,-0.924)--(-0.924,-0.383);
\draw[den] (-0.187,-0.452)--(-0.924,-0.383);
\draw[den] (-0.187,-0.452)--(-0.452,0.187);
\draw[den] (-0.924,-0.383)--(-0.452,0.187);
\draw[den] (-0.924,-0.383)--(-0.383,0.924);
\draw[den] (-0.452,0.187)--(-0.383,0.924);
\draw[den] (-0.452,0.187)--(0.187,0.452);
\node[vtx] at (-0.383,0.924) {};
\node[vtx] at (0.187,0.452) {};
\node[vtx] at (0.924,0.383) {};
\node[vtx] at (0.452,-0.187) {};
\node[vtx] at (0.383,-0.924) {};
\node[vtx] at (-0.187,-0.452) {};
\node[vtx] at (-0.924,-0.383) {};
\node[vtx] at (-0.452,0.187) {};
\end{tikzpicture} &
$\times$ &
\begin{tikzpicture}[baseline={(0,0)},scale=0.95]
\draw[sgC,line width=2.6pt,line cap=round] (-0.500,0.866)--(0.173,0.300);
\draw[sgC,line width=2.6pt,line cap=round] (0.173,0.300)--(1.000,0.000);
\draw[sgC,line width=2.6pt,line cap=round] (1.000,0.000)--(0.173,-0.300);
\draw[sgC,line width=2.6pt,line cap=round] (0.173,-0.300)--(-0.500,-0.866);
\draw[sgC,line width=2.6pt,line cap=round] (-0.500,-0.866)--(-0.346,-0.000);
\draw[sgC,line width=2.6pt,line cap=round] (-0.346,-0.000)--(-0.500,0.866);
\draw[den] (-0.500,0.866)--(0.173,0.300);
\draw[den] (-0.500,0.866)--(1.000,0.000);
\draw[den] (0.173,0.300)--(1.000,0.000);
\draw[den] (0.173,0.300)--(0.173,-0.300);
\draw[den] (1.000,0.000)--(0.173,-0.300);
\draw[den] (1.000,0.000)--(-0.500,-0.866);
\draw[den] (0.173,-0.300)--(-0.500,-0.866);
\draw[den] (0.173,-0.300)--(-0.346,-0.000);
\draw[den] (-0.500,-0.866)--(-0.346,-0.000);
\draw[den] (-0.500,-0.866)--(-0.500,0.866);
\draw[den] (-0.346,-0.000)--(-0.500,0.866);
\draw[den] (-0.346,-0.000)--(0.173,0.300);
\node[vtx] at (-0.500,0.866) {};
\node[vtx] at (0.173,0.300) {};
\node[vtx] at (1.000,0.000) {};
\node[vtx] at (0.173,-0.300) {};
\node[vtx] at (-0.500,-0.866) {};
\node[vtx] at (-0.346,-0.000) {};
\end{tikzpicture}\\[2pt]
{\footnotesize $c=-1$} &  & {\footnotesize $\textcolor{sgA}{A_{3}}=1$} &  & {\footnotesize $\textcolor{sgB}{A_{4}}=-1$} &  & {\footnotesize $\textcolor{sgC}{A_{3}}=1$}
\end{tabular}}

\section{The anti-prisms and the Catalan conjecture}\label{sec:catalan}

The exception found in the previous section concerns the generalised Catalan conjecture, and it is natural to return to the original one~\eqref{eq:Am} for the anti-prisms. We start from the cusp equation of the anti-prism~\cite{He:2024cej} and rewrite the closed formula proposed in~\cite{Bourjaily:2025iad} for the coefficients of the graphs in this equation. Whenever the formula is nonzero it takes the form of a product of signed Catalan numbers, and each factor has a simple graphical interpretation in terms of a segment which contracts to an anti-prism. Except for the anti-prism itself, these contractions give smaller anti-prisms.

This observation suggests two conjectures about the coefficients which make no reference to Catalan numbers. Of the three results below, only the first requires these conjectures. The two conjectures together with the description of the graphs in the cusp equation, which we have verified up to $m=11$, imply~\eqref{eq:Am} at all loops. The same computation, however, proves the identity of Catalan numbers observed in~\cite{Bourjaily:2025iad} independently of the two conjectures.

Finally, using our thirteen-loop coefficients we compute the coefficient of the eighteen-point anti-prism at fourteen loops. We find $A_9=132$, as predicted by~\eqref{eq:Am}, and both conjectures are satisfied by every graph of its cusp equation.

\subsection{The cusp equation of the anti-prism}\label{sec:APeq}

Label the vertices of the $2m$-point anti-prism $0,\ldots,2m{-}1$, so that its denominators are $x^2_{i,i+1}x^2_{i,i+2}$, with indices modulo $2m$. The even and the odd vertices form two $m$-gons, and the $2m$ edges $\{i,i{+}1\}$ zigzag between them in a cycle through all the vertices, which we call the {\em belt} (figure~\ref{fig:apsystem}, first graph). The belt and the two $m$-gons bound $2m$ triangles. Each edge of the belt is the shared edge of exactly one double triangle, and all of these double triangles are related by automorphisms, so the anti-prism appears in exactly one cusp equation~\eqref{eq:cusprule}~\cite{He:2024cej}. Its image is the $(2m{-}1)$-point $f$-graph with the same denominators, now with indices modulo $2m-1$. For $m\ge4$ this graph is not planar, as an explicit $K_5$ minor in appendix~\ref{app:proofs} shows, so the right-hand side vanishes and the equation reads~\cite{He:2024cej}
\begin{align}
\sum_g w_g\, c_g = 0\ , \label{eq:APeq}
\end{align}
where the sum runs over the graphs $g$ of the fibre and $w_g=|f^{\vee}|/|f^{\diamond}_g|$ is the weight of~\eqref{eq:cusprule}. The weights are $1$ or $2$~\cite{He:2024cej}.

The graphs in~\eqref{eq:APeq} were found in~\cite{He:2024cej,Bourjaily:2025iad}. Let $a$ and $b$ be the endpoints of the shared edge of the pinched double triangle, so that $a$ lies on one $m$-gon and $b$ on the other. For $1\le r\le m-2$, draw, as denominator edges, $r-1$ diagonals of the $m$-gon of $a$ from $a$, ending at $i_1,\ldots,i_{r-1}$, and $r-1$ diagonals of the $m$-gon of $b$ from $b$, ending at $j_1,\ldots,j_{r-1}$, and add the numerator $\prod_k x^2_{aj_k}x^2_{bi_k}$, which restores the conformal weights. The $r=1$ graph is the anti-prism itself. We mark the vertices $a$, $b$, $i_k$ and $j_k$, which for $r\ge2$ are the endpoints of the numerator edges, and we label them in the order in which they are met by the {\em walk} along the belt from $b$ to $a$ the long way round, that is, not through the edge $ab$.

There are $\binom{2m-6}{m-3}$ such choices. Turning a graph inside out exchanges the two $m$-gons and identifies the choices in pairs, and the weight $w_g$ is $1$ for a graph that is its own inside-out image and $2$ otherwise~\cite{He:2024cej}. The left-hand side of~\eqref{eq:APeq} is therefore the sum of the coefficients over all choices. At eighteen points there are $924$ choices and $494$ distinct graphs. We have computed the fibre of the anti-prism's image directly up to $m=11$, and it consists of exactly these graphs.

A closed formula for the coefficients of all of these graphs was proposed in the supplemental material of~\cite{Bourjaily:2025iad}. To state it, let $i_0$ and $i_r$ be the two neighbours of $a$ on its $m$-gon, $i_0$ the one that the walk meets first, and define $j_0$ and $j_r$ in the same way for $b$. The diagonals from $a$ divide its $m$-gon into $r$ faces, and the $k$-th face, between the edges $ai_{k-1}$ and $ai_k$, has $s_k$ vertices. In the same way the faces of the $m$-gon of $b$ have $t_1,\ldots,t_r$ vertices. Since each diagonal is an edge of two faces, $s_1+\cdots+s_r=t_1+\cdots+t_r=m+2r-2$. Writing $s_{1,k}=s_1+\cdots+s_k$ and $t_{1,k}=t_1+\cdots+t_k$, with $t_{1,0}=0$, the formula is\footnote{In~\cite{Bourjaily:2025iad} the numbers $m$ and $r$ are called $n$ and $m$, the face sizes $s_k$ and $t_k$ are called $p_k$ and $q_k$, and $C_k$ is written $C(k)$. The faces of the second $m$-gon are listed there in the opposite order, so that $t_{1,k}$ appears as the sum of the last $k$ sizes, and the sign is written as $(-1)^{r+s_{1,r}}$, which is the same.}
\begin{align}
c=(-1)^{m+r}\prod_{k=1}^{r}C_{s_{1,k}-t_{1,k-1}-3}\;C_{t_{1,k}-s_{1,k}}\ , \label{eq:BHST}
\end{align}
where $C_k$ is the $k$-th Catalan number and $C_k=0$ for $k<0$. For the anti-prism, $r=1$ and $s_1=t_1=m$, it gives $(-1)^{m+1}C_{m-3}$, the value~\eqref{eq:Am}. The formula reproduces the published coefficients of all the graphs of~\eqref{eq:APeq} up to sixteen points, and its values were observed to sum to zero, as~\eqref{eq:APeq} requires, up to twenty-eight points~\cite{Bourjaily:2025iad}.

\subsection{The formula in independent variables}\label{sec:freeprod}

The arguments of the Catalan numbers in~\eqref{eq:BHST} have a simple meaning. Let
\begin{align}
\sigma_k=s_{1,k}-2k\ ,\qquad \tau_k=t_{1,k}-2k\ . \label{eq:sigmatau}
\end{align}
Consider the $k$-th face of the $m$-gon of $a$, which contains, besides $a$, $i_{k-1}$, $i_k$ and the $s_k-3$ vertices between them. Thus in going from $i_{k-1}$ to $i_k$ the walk meets $s_k-2$ vertices of this $m$-gon, counting $i_{k-1}$ but not $i_k$. Adding these contributions gives precisely $\sigma_k$, the number of vertices of the $m$-gon of $a$ met before $i_k$. Similarly $\tau_k$ counts the vertices of the $m$-gon of $b$, other than $b$, met before $j_k$. The arguments in~\eqref{eq:BHST} are then $\alpha_k-1$ and $\beta_k$, where
\begin{align}
\alpha_k=\sigma_k-\tau_{k-1}\ ,\qquad \beta_k=\tau_k-\sigma_k\ , \label{eq:xy}
\end{align}
with $\tau_0=0$. The last one, $\beta_r$, vanishes, since $\sigma_r=\tau_r=m-2$, so its factor is $C_0=1$.

The formula therefore vanishes unless $\tau_{k-1}<\sigma_k\le\tau_k$ for every $k$. The walk meets the vertices of the two $m$-gons in turn, starting from $b$, so it reaches $i_k$ at its $(2\sigma_k{+}1)$-th step and $j_k$ at its $(2\tau_k{+}2)$-th. The condition thus says that the walk meets $i_1$ before $j_1$, $j_1$ before $i_2$, and so on: the formula is nonzero exactly when the endpoints {\em alternate} between the two $m$-gons, in the order $b,i_1,j_1,i_2,\ldots,j_{r-1},a$.

On these graphs the variables~\eqref{eq:xy} are independent, apart from their total. Indeed, the $\alpha_k\ge1$ and the $\beta_k\ge0$, $k<r$, add up to $\sigma_r=m-2$, and conversely any such numbers give back the $\sigma_k$ and $\tau_k$ as partial sums, $\sigma_k=\alpha_1+\beta_1+\cdots+\beta_{k-1}+\alpha_k$ and $\tau_k=\sigma_k+\beta_k$, and hence one choice of diagonals. Distributing the sign of~\eqref{eq:BHST} over the factors, with $\sum_k\alpha_k+\sum_k\beta_k=m-2$, the formula becomes
\begin{align}
c=\prod_{k=1}^{r}(-1)^{\alpha_k+1}C_{\alpha_k-1}\ \prod_{k=1}^{r-1}(-1)^{\beta_k}C_{\beta_k}\ , \label{eq:freeprod}
\end{align}
a product with one factor for each variable, where the variables are independent apart from their total. Each factor is the signed Catalan number $(-1)^{p-1}C_{p-3}$ of~\eqref{eq:Am}, at $p=\alpha_k+2$ or at $p=\beta_k+3$, that is, the value that~\eqref{eq:Am} gives to the $2p$-point anti-prism.

\subsection{Segments and two conjectures}

To see the graphical meaning of the factors in~\eqref{eq:freeprod}, consider the $2r-1$ arcs into which the endpoints divide the belt apart from the edge $ab$, where each arc includes both its endpoints. The {\em segment} associated to an arc consists of the vertices of the arc, the vertex of the belt immediately beyond each of its two ends, and $a$ and $b$. Notice that for the first and last arcs, which contain $b$ and $a$ respectively, the vertex beyond that end is just the other of the two.

Suppose now that the endpoints alternate. Counting the steps of the walk then shows that the segment of the arc ending at $i_k$ (at $a$ for $k=r$) has $2(\alpha_k{+}2)$ vertices, whereas that of the arc from $i_k$ to $j_k$ has $2(\beta_k{+}3)$. Thus each segment has an even number $2p$ of vertices with $p_1=\alpha_1+2$, $p_2=\beta_1+3$, $p_3=\alpha_2+2$, \ldots, $p_{2r-1}=\alpha_r+2$ in the order of the belt. The product in~\eqref{eq:freeprod} is precisely the product of the signed Catalan numbers of these segments.

Now contract each vertex outside a segment onto $a$ or $b$, whichever lies on the same $m$-gon as the vertex. Dropping the numerator edges and the loops and keeping one copy of each edge then gives the $2p$-point anti-prism (figure~\ref{fig:apcontract}). If, on the other hand, the endpoints do not alternate, at least one segment has an odd number of vertices and is not an anti-prism. We have checked the sizes and contractions in the alternating case and the presence of at least one segment with an odd number of vertices in the other case by explicit computation for every graph of~\eqref{eq:APeq} up to $m=10$.

Thus for alternating endpoints the formula of~\cite{Bourjaily:2025iad} gives the product of the values predicted by~\eqref{eq:Am} for the anti-prisms of the segments, and otherwise it gives zero. This suggests replacing each signed Catalan number by the actual coefficient of the corresponding anti-prism, whatever this coefficient may be. More precisely, we conjecture that if the endpoints of a graph of~\eqref{eq:APeq} alternate and the segments have $2p_1,\ldots,2p_{2r-1}$ vertices, then its coefficient is
\begin{align}
\text{conjecture (M):}\qquad \boxed{c = A_{p_1}A_{p_2}\cdots A_{p_{2r-1}}}\ , \label{eq:conjM}
\end{align}
where $A_p$ is, as in~\eqref{eq:Am}, the coefficient of the $2p$-point anti-prism, whatever its value. If they do not alternate,
\begin{align}
\text{conjecture (Z):}\qquad \boxed{c = 0}\ . \label{eq:conjZ}
\end{align}
Neither conjecture refers to Catalan numbers. For the anti-prism itself, $r=1$, conjecture~(M) reads $A_m=A_m$ and says nothing. Conjecture~(M) is a factorisation of the coefficient into the coefficients of smaller anti-prisms, along the belt rather than into the tiles of~\eqref{eq:GCC}.

\begin{figure}[t]
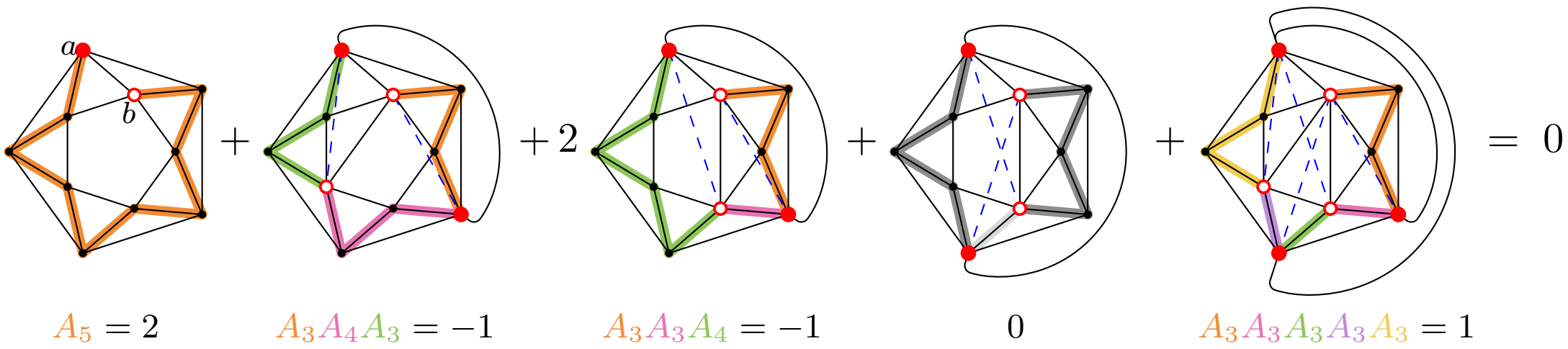

\centering
\figapsystem
\caption{The cusp equation~\eqref{eq:APeq} of the ten-point anti-prism. The edge $ab$ of the pinched double triangle is at the top, with the pentagon of $a$ on the outside and that of $b$ on the inside. Numerator edges are dashed blue lines. The marked vertices $a,i_k$ are shown as filled red dots and $b,j_k$ as open red dots. The thick arcs of the belt join consecutive marked vertices. When the endpoints alternate each arc has the colour of the factor $A_p$ given below the graph for the corresponding segment. In the fourth graph the next marked vertex after $b$ is $j_1$ on the same pentagon. The endpoints thus fail to alternate and the arcs are shown in grey, the darker arcs corresponding to the two segments with seven vertices.}
\label{fig:apsystem}
\end{figure}

\begin{figure}[t]
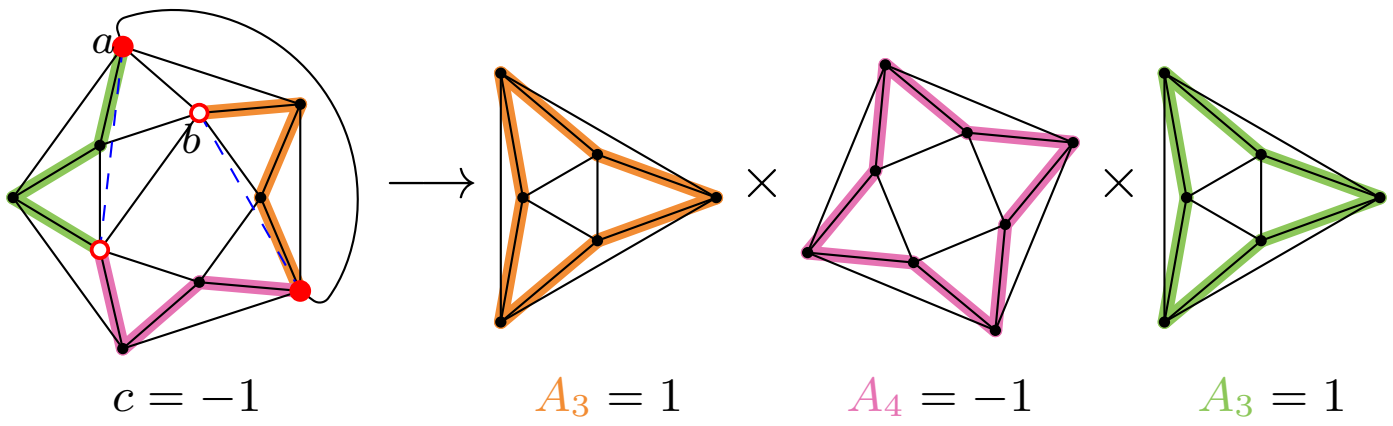

\centering
\figapcontract
\caption{The three segments of the second graph of figure~\ref{fig:apsystem}. For each segment, contract every vertex outside it onto $a$ or $b$ on the same polygon. This gives, in order, the octahedron, the eight-point anti-prism and the octahedron. According to conjecture~(M) the coefficient of the original graph is then the product of their coefficients, $c=A_3A_4A_3=-1$.}
\label{fig:apcontract}
\end{figure}

\subsubsection*{Example}

At ten points, $m=5$, the equation~\eqref{eq:APeq} has five graphs (figure~\ref{fig:apsystem}). In the second, the diagonal $ai_1$ cuts the pentagon of $a$ into faces with $s=(3,4)$ vertices and $bj_1$ cuts that of $b$ into faces with $t=(4,3)$, so that, by~\eqref{eq:sigmatau}, $\sigma_1=1$, $\tau_1=2$ and $\sigma_2=\tau_2=3$. Then $\alpha=(1,1)$ and $\beta_1=1$, and the segments have $2(\alpha_1{+}2)=6$, $2(\beta_1{+}3)=8$ and $2(\alpha_2{+}2)=6$ vertices (figure~\ref{fig:apcontract}). Similarly the third graph has $\alpha=(1,2)$, $\beta_1=0$ and segment sizes $p=(3,3,4)$, and since turning it inside out gives the choice $\alpha=(2,1)$, $\beta_1=0$, it occurs with weight $2$. For the fifth graph $\alpha=(1,1,1)$, $\beta=(0,0)$ and $p=(3,3,3,3,3)$.

The fourth graph, on the other hand, has $\beta_1=-1$, so that its endpoints do not alternate and the formula~\eqref{eq:BHST} gives zero.

Conjecture~(M) gives the second, third and fifth graphs the coefficients $A_3A_4A_3=-1$, $A_3^2A_4=-1$ and $A_3^5=1$, and conjecture~(Z) gives zero to the fourth. The equation then reads $A_5-1-2+0+1=0$, so $A_5=2$, the published value~\cite{Bourjaily:2016evz}.

\subsection{The conjectures imply the Catalan conjecture}

Given~(M) and~(Z), the equation~\eqref{eq:APeq} becomes a recursion. For $r\ge2$ every segment is smaller than the anti-prism, so~\eqref{eq:APeq} fixes $A_m$ in terms of the $A_p$ with $p<m$, starting from $A_3=1$, which the cusp equation of the octahedron fixes from the one-loop coefficient.

To solve the recursion we sum over the independent variables of section~\ref{sec:freeprod}: counted with their weights $w_g$, the graphs with alternating endpoints are the choices of $\alpha_1,\ldots,\alpha_r\ge1$ and $\beta_1,\ldots,\beta_{r-1}\ge0$ with total $m-2$, and their segments have $p_{2k-1}=\alpha_k+2$ and $p_{2k}=\beta_k+3$. Let $G(z)=\sum_{m\ge3}A_mz^m$. A segment in an odd position then contributes a factor $\sum_{\alpha\ge1}A_{\alpha+2}z^\alpha=G/z^2$ and one in an even position a factor $\sum_{\beta\ge0}A_{\beta+3}z^\beta=G/z^3$, so the equations~\eqref{eq:APeq} for all $m\ge4$, together with the octahedron's, are summarised by
\begin{align}
\sum_{r\ge1}\Big(\frac{G}{z^2}\Big)^r\Big(\frac{G}{z^3}\Big)^{r-1}=z\ ,\qquad\text{i.e.,}\qquad G^2+z^2G=z^5\ . \label{eq:quadratic}
\end{align}
Its only power-series solution starting at $z^3$ is $G=\tfrac12z^2\big(\sqrt{1+4z}-1\big)=z^3-z^4+2z^5-5z^6+14z^7-\ldots$, whose coefficients are the signed Catalan numbers~\eqref{eq:Am}. So~(M) and~(Z) imply the Catalan conjecture at all loops, given the description of the graphs of~\eqref{eq:APeq} in section~\ref{sec:APeq}, which we have verified up to $m=11$. The two conjectures are stronger than the Catalan conjecture: they fix the coefficient of every graph of~\eqref{eq:APeq}, not only of the anti-prism.

\subsubsection*{The sum identity}

Notice that the same computation proves a statement which is independent of~(M) and~(Z) and even of the correlator itself. Indeed, take for the $A_p$ the signed Catalan numbers~\eqref{eq:Am}, which solve~\eqref{eq:quadratic}. Then, by~\eqref{eq:freeprod}, the sum on the left of the first equality in~\eqref{eq:quadratic} generates the sums of the values of~\eqref{eq:BHST} over all choices. Equating coefficients shows that the sum vanishes for each $m\ge4$, proving the identity observed in~\cite{Bourjaily:2025iad}.

With $C(w)=\sum_{n\ge0}C_nw^n$ the generating function of the Catalan numbers, $G=z^3C(-z)$, and~\eqref{eq:quadratic} is the functional equation $C=1+wC^2$~\cite{Stanley:2015} at $w=-z$. The identity then reads $\sum_{k\ge0}(-w)^kC^{2k+1}=C/(1+wC^2)=1$, a classical one: the coefficient of $w^n$ in $w^kC^{2k+1}$ is $\frac{2k+1}{n+k+1}\binom{2n}{n-k}$, these coefficients form the Riordan array $(C(w),wC(w)^2)$~\cite{Shapiro:1991}, and its alternating row sums vanish for $n\ge1$~\cite{OEIS:A039599}.

\subsection{Eighteen points}

Up to sixteen points the $A_p$ are the signed Catalan numbers, so~(M) and~(Z) are equivalent there to the formula of~\cite{Bourjaily:2025iad}, which reproduces the published coefficients; we have also checked them directly against these coefficients. At eighteen points, fourteen loops, there are no data, but we can compute the coefficients as in section~\ref{sec:families}, from the local $14\to13$ cusp equations and our thirteen-loop coefficients, with $A_9$ as an unknown. Each graph is first tested with the rung rule, as in section~\ref{sec:computation}. For the first step below we have checked that every use of the rung rule is a cusp equation with a single member of weight one (appendix~\ref{app:proofs}), so that no rule beyond the cusp rule is used there. In the second step we use the rung rule as in section~\ref{sec:computation}. Of the $493$ graphs of~\eqref{eq:APeq} other than the anti-prism, $106$ inherit a nonzero thirteen-loop coefficient in this way and $345$ vanish, because one of their rung-rule images is non-planar or is not among the nonzero thirteen-loop graphs. The remaining $42$ have no configuration of the rung rule.

We then open the fibres of all double triangles of the $149$ graphs not found to vanish (including the anti-prism), test the new graphs with the rung rule, and solve the system exactly. This first step gives $2{,}706$ equations on $21{,}243$ fourteen-loop graphs, which determine
\begin{align}
A_9=132\  \label{eq:A9}
\end{align}
and the coefficients of the remaining $42$ graphs. As a check, the fibres of the new graphs not found to vanish are opened in a second step. This gives $105{,}179$ equations on $280{,}392$ graphs, and reproduces the same $43$ coefficients with no equation violated.

Neither conjecture enters the computation, and it is only at this stage that the comparison is made. All $494$ coefficients satisfy~(M) and~(Z), the $127$ graphs with alternating endpoints having coefficient~\eqref{eq:conjM} and the other $367$ having vanishing coefficient. For the anti-prism itself, however, conjecture~(M) is an identity, and this is thus a test of~(M) on $126$ graphs and of~(Z) on $367$.

As a control, we ran the same computation at twelve, fourteen and sixteen points, with the published coefficients one loop below as input. The first step determines $A_6=-5$, $A_7=14$ and $A_8=-42$ and the coefficients of all the other graphs of~\eqref{eq:APeq}, all equal to the published ones, and the second step confirms them. At each of the three orders, adding one to a single input coefficient that enters the derivation of the anti-prism's value makes the system inconsistent.

As for the families of section~\ref{sec:families}, the computation at eighteen points uses our thirteen-loop coefficients, setting the coefficient of every thirteen-loop $f$-graph which we did not find to zero. The value of $A_9$, however, depends on only five of our coefficients. Indeed, if all $16{,}570$ thirteen-loop coefficients entering the first step are left as unknowns, the same equations still imply
\begin{align}
A_9=-2\,x_1+\frac{48}{5}\,x_2+x_3+x_4+3\,x_5\ , \label{eq:A9five}
\end{align}
where $x_1,\ldots,x_5$ are the coefficients of five thirteen-loop $f$-graphs, with $x_1=-42$, $x_2=5$ and $x_3=x_4=x_5=0$. All five were found by our computation, and their $d$-graphs are 4-connected. The values $-42$ and $5$ are inherited from twelve loops with the rung rule, and the first belongs to the only thirteen-loop $f$-graph with coefficient $-42$ (section~\ref{sec:results}). The other three graphs have no configuration of the rung rule, and their zeros follow from the $13\to12$ cusp equations that we solved in section~\ref{sec:computation}. So~\eqref{eq:A9} rests on the fourteen-loop equations and on these five coefficients, and no other thirteen-loop coefficient is needed. Since the anti-prism appears in one cusp equation only, its coefficient is determined once and is not overdetermined.

\section{Conclusions and outlook}\label{sec:conclusions}

In this paper we have determined the integrand of the four-point correlator of planar $\cN=4$ SYM at thirteen loops from the twelve-loop integrand using the cusp and triangle rules. The observation that the nonzero graphs visible to the cusp rule are connected through cusp equations at lower loops makes it possible to generate the ansatz and the cusp equations together. In this way we have built only that part of the zero sector which the equations reach. In the course of this computation we have also found one twelve-loop coefficient which differs from the published value.

The thirteen-loop vector, extended by zero, satisfies every $13\to12$ cusp and triangle equation exactly, but it does not follow that every nonzero $f$-graph has been found. The identification of the vector with the correlator rests on assumptions (i)--(iii) of section~\ref{sec:assumptions} and, for the graphs without a double triangle, on assumption~(iv) of section~\ref{sec:invisible}. Since the correlator also satisfies every $13\to12$ equation, any missing coefficients, together with the errors they induce in the coefficients found, would have to solve the homogeneous equations of both rules. The same combination would also have to vanish in the seventeen-point light-like limit of~\cite{Dian:companion} at the points where this limit was evaluated.

It would thus be interesting to prove that the nonzero $f$-graphs visible to the cusp rule are always connected through cusp equations, as observed at lower loops. A proof that $f$-graphs whose $d$-graph has connectivity less than three have vanishing coefficients at all loops, as observed in the complete data up to twelve loops, is also missing. One could furthermore look for a light-like or other limit sensitive to the remaining cases.

Quite independently of whether all the graphs have been found, the $13\to12$ rules themselves leave an ambiguity. At twelve loops the cusp rule left one free parameter among the visible graphs, involving just two of them, and the triangle rule fixed it~\cite{Bourjaily:2025iad}. At thirteen loops we have found two families of $f$-graphs with one free parameter each. Together the two families involve more than a million graphs in our ansatz, and the triangle rule fixes neither parameter. Both have been fixed with local $14\to13$ cusp equations.

It is interesting in this respect to return to the seventeen-point light-like limit. In the four finite-field evaluations, with the other coefficients held fixed, this limit confirms the difference of the two parameters but is insensitive to a common shift of both. This insensitivity suggests an identity between the light-like limits of the two kernel directions which we have not proved, while the common shift is fixed by the local fourteen-loop equations alone. It would be interesting to understand this possible cancellation, and to find another limit of the correlator which fixes the remaining combination. More generally, which graphs give rise to such kernels of the $\ell\to\ell{-}1$ rules and why does the triangle rule fail to detect them?

The freedom left by the rules may well be more important still at fourteen loops. At thirteen loops the construction generates about four graphs for each nonzero coefficient, avoiding an enumeration of the full ansatz. The construction could be applied at fourteen loops to see how this ratio and the cost of the equations grow and how the undetermined sector develops. With the two parameters left free in the input, the fourteen-loop computation would also determine their values again, this time from a much larger set of equations.

For one of the thirteen-loop polygon-framed fishnets the cusp rule and three published twelve-loop coefficients give a value which contradicts the generalised Catalan conjecture of~\cite{Bourjaily:2025iad} as stated. For the eighteen-point anti-prism, on the other hand, we have computed from our thirteen-loop coefficients the value $132$ predicted by the original Catalan conjecture.

We have reduced the original conjecture to the two conjectures~(M) and~(Z) of section~\ref{sec:catalan}, given the description of the graphs in the cusp equation of the anti-prism. At eighteen points~(M) and~(Z) hold for all $494$ graphs in this equation. It would be very interesting to prove these two statements directly, since both concern the coefficients of graphs built from anti-prisms and neither makes any reference to Catalan numbers; in particular,~(M) is a factorisation along the belt. One can also ask whether there is a corrected product formula for fishnets with crossing long threads and, if so, whether it is related to the factorisation~(M).

Finally, it would be interesting to use the light-like limits of this correlator~\cite{Bourjaily:2016evz,Heslop:2018zut} to extract the four-point amplitude at thirteen loops and the higher-point amplitudes at lower loops, as was done for the four-point amplitude at twelve loops in~\cite{Bourjaily:2025iad}.

\section*{Acknowledgements}
We thank Paul Heslop for helpful discussions and for his contribution to the Mathematica implementation of the inverse cusp rule, from which this project developed. This research was supported in part through the Maxwell computational resources operated at Deutsches Elektronen-Synchrotron DESY, Hamburg, Germany.

\appendix
\section{Data and code}\label{app:data}

In this appendix we describe the coefficient files, their encoding, the ancillary file and the code.

\subsection*{The data}

The coefficients are released as the dataset~\cite{Dian:dataset}, with one file per loop order:
\begin{itemize}
\item \texttt{f\_graphs/f\_graph\_<L>.parquet}, one file for each loop order $\ell=1,\ldots,13$, with \texttt{<L>} replaced by $\ell$: one $f$-graph with nonzero coefficient per row. Loops one to twelve reproduce the data of~\cite{Bourjaily:2025iad}, with the coefficient~\eqref{eq:corrected} at twelve loops. The thirteen-loop file has $696{,}805{,}459$ rows.
\item \texttt{SHA256SUMS}: the checksums of all files.
\end{itemize}
The four columns of each coefficient file are
\begin{itemize}
\item \texttt{Dial}: the $d$-graph, as one comma-separated field per vertex listing its neighbours in clockwise order in the plane embedding. The vertices are the letters \texttt{a}, \texttt{b}, \ldots, \texttt{q}, and there are $n=4+\ell$ of them.
\item \texttt{Numerator}: the numerator, in the notation of~\cite{Bourjaily:2025iad}. Field zero lists the distinct first arguments and field $i$ the partners of the $i$-th of them, a repeated letter meaning a power; for example \texttt{ab,c,d} is $x^2_{ac}x^2_{bd}$, and the empty string is $1$.
\item \texttt{coeff\_num}, \texttt{coeff\_den}: the coefficient as a fraction in lowest terms, with positive denominator.
\end{itemize}
From two loops onwards the labelling is canonical, in the following sense. The letters assigned to the vertices of the $d$-graph are obtained with \texttt{nauty}~\cite{McKay:2013vrg}. Each field of \texttt{Dial} starts with the smallest neighbour and the lexicographically smaller of the two mirror embeddings is retained. Finally the smallest numerator under the automorphisms of the $d$-graph is chosen, and thus each $f$-graph has exactly one row. The one-loop $f$-graph, which is not planar, retains the form of~\cite{Bourjaily:2025iad}.

Only nonzero coefficients are listed. {\em What can be inferred from the absence of an $f$-graph depends on the loop order. For $\ell\le12$ the list is complete and the coefficient vanishes. For $\ell=13$ an absent $f$-graph has coefficient zero in our vector. The file does not say whether the equations forced this coefficient to vanish, whether the coefficient was assumed to vanish or whether the graph was never generated} (section~\ref{sec:coverage}).

The corrected twelve-loop coefficient belongs to the row given in appendix~\ref{app:twelve}. The three thirteen-loop $f$-graphs without a double triangle of~\eqref{eq:dtless} are
\begin{center}
\small
\begin{tabular}{lrp{9.2cm}l}
\toprule
coefficient & $|\Aut|$ & \texttt{Dial} & numerator \\
\midrule
$3/4$ & $2$ & \texttt{bpcq,\allowbreak aqoi,\allowbreak apnh,\allowbreak jnpl,\allowbreak koqm,\allowbreak hjmq,\allowbreak iklp,\allowbreak cnfq,\allowbreak bogp,\allowbreak dmfn,\allowbreak elgo,\allowbreak dgkm,\allowbreak efjl,\allowbreak cdjh,\allowbreak beki,\allowbreak aigdc,\allowbreak ahfeb} & \texttt{p,q} \\
$4$ & $12$ & \texttt{bcpm,\allowbreak amqd,\allowbreak adnp,\allowbreak bqnc,\allowbreak gjoq,\allowbreak hqoi,\allowbreak eqmk,\allowbreak flnq,\allowbreak fopl,\allowbreak ekpo,\allowbreak gmpj,\allowbreak hipn,\allowbreak akgb,\allowbreak cdhl,\allowbreak ejif,\allowbreak aclijk,\allowbreak bgefhd} & \texttt{p,qq} \\
$-15/4$ & $4$ & \texttt{bced,\allowbreak adkq,\allowbreak aqpe,\allowbreak amlb,\allowbreak acon,\allowbreak gjpq,\allowbreak fklj,\allowbreak ijmn,\allowbreak hopj,\allowbreak fghi,\allowbreak blgq,\allowbreak dmgk,\allowbreak dnhl,\allowbreak eohm,\allowbreak epin,\allowbreak cfio,\allowbreak bkfc} & (empty) \\
\bottomrule
\end{tabular}
\end{center}

\subsection*{The ancillary file}

\begin{itemize}
\item \texttt{fishnet\_certificate.json}: the fifteen thirteen-loop $f$-graphs and the fifteen cusp equations of appendix~\ref{app:fishnet}, with the denominator and numerator edges of each graph on the vertices $1,\ldots,17$, the double triangle to be pinched in each member, the images, the orders of the symmetry groups, the multipliers, and the three twelve-loop images with their published coefficients.
\end{itemize}

\subsection*{The code}

The code is available at~\cite{Dian:code}, under the MIT licence. Its README and \texttt{docs/REPRODUCE.md} give the commands for every result of this paper, stage by stage, with the measured costs. It contains:
\begin{itemize}
\item \texttt{src/bootstrap\_rules/}: the Python package, with the $f$-graphs and their encoding, canonical forms (with \texttt{nauty}~\cite{McKay:2013vrg}), symmetry factors, the pinch and the generation of fibres, the cusp, triangle and rung rules, and exact solvers;
\item \texttt{native/}: the C\texttt{++} programs of section~\ref{sec:computation}: \texttt{plrun}, which generates the thirteen-loop ansatz together with the cusp equations, solves them exactly and checks the unopened fibres; \texttt{pltri}, which evaluates every triangle equation of a vector; and \texttt{plelim}, the exact elimination by connected components;
\item \texttt{scripts/}: a Python implementation of the same method, used for the checks at lower loops; the triangle closure that generates and fixes the DT-less graphs; the comparison with the published data; the construction of the fishnets of section~\ref{sec:fishnets} and of the equations of their exception; and the download and decoding of the published data of~\cite{Bourjaily:2025iad};
\item \texttt{harness/}: the stages around \texttt{plrun} (input preparation, the exact check of the cusp equations, the family values, the DT-less closure, the triangle check), the local fourteen-loop equations of sections~\ref{sec:families} and~\ref{sec:catalan}, the export of the thirteen-loop file, and the checks of every stage;
\item \texttt{jobs/}: the job scripts of the runs, as made on the Maxwell cluster at DESY;
\item \texttt{reference/}, \texttt{release/}, \texttt{paper/}: the expected values that the checks read, the conversion to the released dataset, and the sources of this paper's ancillary file and figures;
\item \texttt{tests/}: the test suite.
\end{itemize}

\subsection*{How the code was written}

The author directed and checked the work. The implementation, in Python and C\texttt{++}, was written almost entirely with Claude models (Anthropic), mainly Opus 5 and 5.5 and Fable 5 and 5.1. Its milestones were reviewed independently by other AI models: the Python implementation and the fishnet result by OpenAI's Codex. It started from the author and Paul Heslop's Mathematica implementation of the inverse cusp rule and of the walk through the kernel of the cusp equations, an early contribution to this project. What carries the correctness of the results is not the tools but the checks: exact arithmetic throughout, the published coefficients up to twelve loops reproduced apart from the correction of appendix~\ref{app:twelve}, every equation checked exactly, the light-like limit of~\cite{Dian:companion}, and the equations of the fishnet exception generated by two different algorithms.

\section{The cusp equations of the fishnet exception}\label{app:fishnet}

In this appendix we give the fifteen cusp equations that determine $c(G)=3$ from three published twelve-loop coefficients, as described in section~\ref{sec:fishnets}. We call the fifteen thirteen-loop $f$-graphs involved $G$, $A$, $B$, $Z$ and $X_1,\ldots,X_{11}$, and write $c_G:=c(G)$, and so on, for their coefficients. Each equation of table~\ref{tab:fishneteqs} is one cusp equation~\eqref{eq:cusprule}, i.e., one fibre, and every member enters with weight one. Its right-hand side is zero when the twelve-loop image is not planar, and otherwise the published coefficient of the image.

\begin{table}[h]
\centering
\begin{tabular}{rrll}
\toprule
$i$ & $y_i$ & equation & image \\
\midrule
1 & $+1$ & $c_G + c_A + c_B + c_Z = 0$ & non-planar \\
2 & $-1$ & $c_A + c_{X_{1}} + c_{X_{2}} = 0$ & non-planar \\
3 & $-1$ & $c_B + c_{X_{3}} + c_{X_{4}} = 0$ & non-planar \\
4 & $+1$ & $c_{X_{1}} = 0$ & non-planar \\
5 & $-1$ & $c_{X_{5}} + c_{X_{6}} = 0$ & non-planar \\
6 & $+1$ & $c_{X_{5}} = 0$ & non-planar \\
7 & $-1$ & $c_Z = 0$ & non-planar \\
8 & $+1$ & $c_{X_{2}} + c_{X_{6}} + c_{X_{7}} + c_{X_{8}} = 0$ & non-planar \\
9 & $+1$ & $c_{X_{3}} = -\tfrac{1}{2}$ & planar, $c^{(12)}=-1/2$ \\
10 & $-1$ & $c_{X_{7}} = -2$ & planar, $c^{(12)}=-2$ \\
11 & $+1$ & $c_{X_{4}} + c_{X_{9}} = \tfrac{3}{2}$ & planar, $c^{(12)}=3/2$ \\
12 & $-1$ & $c_{X_{9}} + c_{X_{10}} = 0$ & non-planar \\
13 & $+1$ & $c_{X_{10}} = 0$ & non-planar \\
14 & $-1$ & $c_{X_{8}} + c_{X_{11}} = 0$ & non-planar \\
15 & $+1$ & $c_{X_{11}} = 0$ & non-planar \\
\bottomrule
\end{tabular}
\caption{The fifteen cusp equations determining $c_G$. The second column gives the multipliers $y_i$ with which the equations are to be added. Only equations 9--11 have planar images. The corresponding twelve-loop $f$-graphs are given below with their published coefficients.}
\label{tab:fishneteqs}
\end{table}

The sum $\sum_i y_i\,(\text{equation } i)$ has left-hand side exactly $c_G$, and right-hand side $-\tfrac12+2+\tfrac32=3$. Read step by step, the equations give:
\begin{enumerate}
\item the five homogeneous single-member equations 4, 6, 7, 13 and 15 give $c_{X_{1}}=c_{X_{5}}=c_Z=c_{X_{10}}=c_{X_{11}}=0$;
\item equations 5, 12 and 14 then give $c_{X_{6}}=c_{X_{9}}=c_{X_{8}}=0$;
\item equations 9 and 10 give $c_{X_{3}}=-1/2$ and $c_{X_{7}}=-2$, and equation 11 gives $c_{X_{4}}=3/2$;
\item equation 8 gives $c_{X_{2}}=2$, and then equation 2 gives $c_A=-2$ and equation 3 gives $c_B=-1$;
\item finally equation 1, the equation~\eqref{eq:Geq}, gives $c_G=3$.
\end{enumerate}
The fifteen equations were generated by two different algorithms of our code, which agree member by member and weight by weight. One is the generator used in our main computation, and the other tries all splittings of the cusp vertex.

It is also possible to obtain the same result without singling out these fifteen equations. Consider all the cusp equations of $G$, $A$, $B$ and of every graph appearing in their equations, treating every thirteen-loop coefficient as unknown. This gives a consistent system of $7{,}044$ equations in $15{,}052$ unknowns which determines $c(G)=3$, $c(A)=-2$ and $c(B)=-1$.

The three twelve-loop coefficients were read from the data of~\cite{Bourjaily:2025iad}, and the three images are given in the following table in the labelling of those data.
\begin{center}
\small
\begin{tabular}{lp{9.6cm}l}
\toprule
coefficient & \texttt{Dial} & numerator \\
\midrule
$-1/2$ & \texttt{bckihj,\allowbreak ajdpc,\allowbreak abpfk,\allowbreak bjlnp,\allowbreak gmloi,\allowbreak cpngk,\allowbreak ekfnm,\allowbreak aioj,\allowbreak aeoh,\allowbreak ahdb,\allowbreak acfg,\allowbreak doem,\allowbreak egnl,\allowbreak dmgf,\allowbreak elhi,\allowbreak bdfc} & \texttt{abc,dg,f,e} \\
$-2$ & \texttt{egmofn,\allowbreak dfomgh,\allowbreak flikn,\allowbreak bhpjl,\allowbreak akphg,\allowbreak aobcn,\allowbreak aehbm,\allowbreak bgepd,\allowbreak cljk,\allowbreak dpil,\allowbreak cien,\allowbreak cdji,\allowbreak agbo,\allowbreak afck,\allowbreak ambf,\allowbreak dhej} & \texttt{abdf,bh,c,e,g} \\
$3/2$ & \texttt{bckijh,\allowbreak ahopc,\allowbreak abpgk,\allowbreak fmgpo,\allowbreak fjnlm,\allowbreak dohem,\allowbreak cpdlk,\allowbreak afob,\allowbreak aknj,\allowbreak aine,\allowbreak acgi,\allowbreak engm,\allowbreak dfel,\allowbreak ejil,\allowbreak bhfd,\allowbreak bdgc} & \texttt{abc,fg,e,d} \\
\bottomrule
\end{tabular}
\end{center}
The ancillary file \texttt{fishnet\_certificate.json} gives the fifteen equations together with the fifteen thirteen-loop graphs. Each graph is specified by its lists of denominator and numerator edges on the vertices $1,\ldots,17$. For every member of every equation the file marks the double triangle to be pinched, and for every equation it gives the image and the orders of the symmetry groups in~\eqref{eq:cusprule}, so that each equation can be checked by hand. The \texttt{Dial} of $G$ in the labelling of our data is
\begin{center}
\parbox{0.9\textwidth}{\centering\small\texttt{efon,\allowbreak gpqh,\allowbreak inpl,\allowbreak jkqo,\allowbreak anim,\allowbreak amjo,\allowbreak bmlp,\allowbreak bqkm,\allowbreak clen,\allowbreak dofk,\allowbreak djhq,\allowbreak cpgi,\allowbreak eghf,\allowbreak aocie,\allowbreak afjdn,\allowbreak bglcq,\allowbreak bpdkh}}
\end{center}
with numerator \texttt{no,q,p}, i.e., $x^2_{nq}x^2_{op}$; the other numerator of this $d$-graph, \texttt{no,p,q}, has coefficient $-2$.

\section{Cost}\label{app:costs}

In this appendix we list the measured cost of the thirteen-loop computation (table~\ref{tab:costs}). It ran as a chain of four jobs on the Maxwell cluster at DESY, each on one node with two 64-core AMD EPYC processors ($128$ cores, $256$ hardware threads) and 768\,GB of memory, each job resuming from the checkpoint of the previous one.

\begin{table}[h]
\centering
\begin{tabular}{lp{7.6cm}rr}
\toprule
job & content & wall & peak memory \\
\midrule
1 & initial generation: rung-rule pre-images and the first fibres & 23\,h\,51\,min & 305\,GiB \\
2 & iterative generation and solution & 8\,h\,43\,min & 320\,GiB \\
3 & exact solution by connected components & 59\,min & 342\,GiB \\
4 & family values, final checks, cusp and triangle equations & 38\,h\,49\,min & 375\,GiB$^*$ \\
\midrule
 & total & 72\,h\,22\,min & \\
 & core-hours ($128$ cores) & $\approx9{,}300$ & \\
\bottomrule
\end{tabular}
\caption{Wall time and peak memory for each job of the thirteen-loop computation. The memory column gives the peak anonymous memory of the main process. Each job ran on one node (AMD EPYC 9554 for jobs 1, 2 and 4, EPYC 9534 for job 3). $^*$The check of the triangle equations in job 4 had a peak memory use of 406\,GiB.}
\label{tab:costs}
\end{table}

Of the $59$ minutes taken by job~3, only $19$ seconds were spent on the exact elimination itself. By comparison, the check of the unopened fibres took $27.2$ hours, while generating the rung-rule pre-images took $2.9$ hours and gave $990{,}349{,}802$ equations. The exact check of the cusp equations took one hour, the final search for DT-less graphs $3.4$ hours and the check of all triangle equations about $40$ minutes. Peak disk use was $0.73$\,TB.
Here core-hours are obtained by multiplying the wall time by the $128$ physical cores of a node; counting hardware threads would double the result. For comparison, the twelve-loop computation starting from eleven loops takes $1.6$ hours from start to finish on one node (section~\ref{sec:computation}).

The local fourteen-loop computations are excluded from the total in table~\ref{tab:costs}. The first one, described in section~\ref{sec:families}, took about $2.5$ hours on one node and the eighteen-point computation of section~\ref{sec:catalan} about seven minutes. The second neighbourhood and the checks of section~\ref{sec:families} were run as separate jobs.

\section{The structure of a fibre}\label{app:proofs}

In this appendix we state the two structural facts that the computation uses to generate fibres, sketch their proofs, and give the $K_5$ minor of the anti-prism's image used in section~\ref{sec:catalan}.

Let $g$ be a cusp-highlighted image, with cusp $(u;w_1,w_2)$, where $u$ is the vertex created by the pinch~\eqref{eq:pinch} and $w_1,w_2$ are the vertices $1$ and $3$. Let the host $H$ be the graph of the denominator edges of $g$, without the edge $w_1w_2$ if it is among them. The pinch always produces one factor $1/x^2_{w_1w_2}$, so this edge is not present in the pre-image unless $g$ has a double pole there, a case that we exclude. Suppose that $H$ is simple, planar and 3-connected, so that its plane embedding is unique~\cite{Whitney:1932}. The two edges $uw_1$ and $uw_2$ split the faces of $H$ around $u$ into two arcs. Call the union of the faces in each arc a {\em big face}, let $U$ and $L$ be the sets of vertices of the two big faces, and set
\begin{align}
k=|U|-4\ ,\qquad N=|U|+|L|-8\ .
\end{align}

\subsubsection*{The fibre}

To construct a pre-image, first undo the factor $1/x^2_{w_1w_2}$ introduced by the pinch. This amounts to removing the denominator edge $w_1w_2$ if it is present and adding a numerator edge $w_1w_2$ otherwise. Now replace $u$ by two adjacent vertices $u_+$ and $u_-$, joining them by denominator edges to every vertex of $U\setminus\{u\}$ and $L\setminus\{u\}$ respectively. Of the edges present before this splitting, keep all those not incident to $u$.

Notice that the conformal weight is now too large at each vertex of the big faces which was not a neighbour of $u$ in $H$, and that this excess is cancelled by numerator edges to $u_\pm$. The multiset of possible endpoints of the numerator edges, the {\em free numerator points}, consists of each vertex of $(U\cup L)\setminus(\{u\}\cup N_H(u))$ once, where $N_H(u)$ denotes the set of neighbours of $u$ in $H$, together with the numerator partners of $u$ in $g$, counted with multiplicity.

Counting conformal weights at $u$ gives exactly $N$ elements in this multiset. To obtain conformal weight four at $u_\pm$, it is then necessary to join $k$ of these elements to $u_+$ and the remaining $N-k$ to $u_-$. Thus choosing $k$ of the $N$ labelled elements, joining them by numerator edges to $u_+$ and the rest to $u_-$ and cancelling numerator and denominator edges on the same pair gives $\binom{N}{k}$ candidates, where repeated elements can give identical ones.

The fibre of $g$ consists precisely of the isomorphism classes of these candidates with the double triangle $u_+u_-w_1$, $u_+u_-w_2$ highlighted. In particular, for $k=0$ or $k=N$ there is no choice to make and the single $f$-graph in the fibre can be written down directly from $g$.

The proof rests on two standard facts about 3-connected plane graphs, the uniqueness of the embedding and that two faces meet in at most a vertex or an edge. It has three steps.
\begin{itemize}
\item {\em The number $N$.} By the second fact a vertex other than $u$, $w_1$ and $w_2$ cannot lie on faces of both arcs, so $U\cap L=\{u,w_1,w_2\}$. The neighbours of $u$ all lie in $U\cup L$. If $u$ has $d$ neighbours in $H$, then $|U|+|L|-4-d$ vertices of $U\cup L$ other than $u$ are not among them, and conformal weight four at $u$ gives $d-4$ numerator edges at $u$. The sum is $N=|U|+|L|-8$.
\item {\em Every choice is a pre-image.} The two vertices $u_+$ and $u_-$ can be drawn inside the two big faces, joined to all the vertices on their boundaries, and to each other, without crossings. So the graph before the cancellations is planar, and removing edges keeps it planar. The weights are correct by construction. Identifying $u_+$ with $u_-$ undoes the splitting and gives back $g$.
\item {\em Every pre-image is of this form.} Consider a pre-image with double triangle $u_+u_-w_1$, $u_+u_-w_2$. In the plane drawing each of the two triangles must bound an empty face on the side away from the other cusp end. Indeed, a vertex inside the triangle on that side could be connected to the rest of the graph only through the corners of the triangle and thus, after the pinch, only through $u$ and one $w_i$, so that removing these two vertices would disconnect $H$, contrary to the hypothesis. The pinch therefore contracts an edge between two empty triangles and gives the plane embedding of $H$, with the neighbours of $u_+$ in one of the two arcs and those of $u_-$ in the other. A vertex joined to $u_+$ by a denominator and to $u_-$ by a numerator disappears from the neighbours of $u$ in the pinch, but it still lies on a big face, because removing its edge merges two faces at $u$. The weights at each vertex and at $u_\pm$ then fix the numerators up to the choice above.
\end{itemize}

When $H$ does not satisfy these assumptions we do not use the closed form. A fibre can always be found by trying all splittings. One undoes one factor $1/x^2_{w_1w_2}$, and inserts the edge $u_+u_-$ and the four edges from $u_\pm$ to $w_1$ and $w_2$. For every other vertex $z$, let $e_{uz}$ be the number of denominator edges minus the number of numerator edges between $u$ and $z$. One writes $e_{uz}=e_{+z}+e_{-z}$ with integers $e_{\pm z}\le1$, also when $e_{uz}=0$, and keeps the splittings with conformal weight four at $u_\pm$ that are planar and pinch back to $g$. There are finitely many. In these cases our programs use a faster generator, which we have tested against this enumeration.

We have also checked the closed form against a direct enumeration of the fibres, for every cusp with a planar 3-connected host of every seven-loop image ($14{,}460$ cusps): the fibre member by member, the bound $|\text{fibre}|\le\binom{N}{k}$, and the singleton case.

\subsubsection*{The rung rule}

Suppose in addition that one of the two big faces is a square $\{u,w_1,v,w_2\}$. Labelling this face first gives $k=0$, and the only member of the fibre is then the rung-rule pre-image~\eqref{eq:rungrule} of $g$. To recover the rung rule $c^{(\ell)}=c^{(\ell-1)}$ it remains to show that the weight in~\eqref{eq:cusprule} is one. In other words the stabilisers of the highlighted cusp in $\Aut(g)$ and of the highlighted double triangle in $\Aut$ of the pre-image must have the same order. To see this, note that an automorphism of the pre-image that preserves the double triangle descends to an automorphism of $g$ that preserves the cusp. Only the exchange of $u_+$ and $u_-$ with every other vertex fixed could become trivial, and it is not an automorphism, since the two vertices have different neighbours. Conversely, an automorphism of $g$ that preserves the cusp maps the pair of big faces to itself, and so lifts to the pre-image, whose construction involves no choice when $k=0$.

In the computations we apply the rung rule at every vertex $z$ of degree four whose neighbours form a square, including those where a diagonal numerator has cancelled against a denominator, without testing whether $H$ is 3-connected. This is the rule as it is stated and derived in~\cite[section~3.1]{Bourjaily:2016evz} for a square that contains only the vertex $z$. When the $d$-graph of the $f$-graph is 3-connected, which we assume for all nonzero graphs, the square at $z$ is always of this kind: since $z$ has no other neighbours, a further vertex inside one of the four triangles at $z$ could be connected to the rest only through two corners of the square. To use the rung rule as a cusp equation, on the other hand, one needs the fibre to have a single member. In the first step of the eighteen-point computation of section~\ref{sec:catalan} we have therefore checked it directly: for each of the $45{,}200$ pairs of a graph and a rung-rule image used there, $11{,}179$ of them with a non-planar image, we opened the fibre of a double triangle at that vertex, and found that it consists of the graph alone, with weight one.

\subsubsection*{The image of the anti-prism}

The image of the $2m$-point anti-prism in its cusp equation (section~\ref{sec:catalan}) is the graph on $\mathbb{Z}_n$, $n=2m-1$, with edges $\{i,i+1\}$ and $\{i,i+2\}$. For odd $n\ge5$ it contracts onto $K_5$, and so is not planar. Consider the five connected sets $\{0\}$, $\{1\}$, $\{2\}$, the odd vertices $3,5,\ldots,n-2$ and the even vertices $4,6,\ldots,n-1$, each of the last two being a path of edges $\{i,i+2\}$. The ten pairs of sets are joined by the edges $01$, $02$, $12$, $13$, $23$, $24$, $34$, $(n{-}2)0$, $(n{-}1)0$ and $(n{-}1)1$. The last three need $n$ odd: for even $n$, the anti-prism itself, the vertex $n-1$ is odd and the pair of $\{1\}$ and the even vertices is not joined.

\newcommand{\figrowsix}{%
\begin{tikzpicture}[fg,scale=1.3]
\coordinate (r0) at (0.707,0.707);
\coordinate (r1) at (-0.707,0.707);
\coordinate (r2) at (0.707,-0.707);
\coordinate (r3) at (0.620,-0.000);
\coordinate (r4) at (0.000,0.620);
\coordinate (r5) at (-0.000,-0.270);
\coordinate (r6) at (-0.270,-0.000);
\coordinate (r7) at (0.270,-0.000);
\coordinate (r8) at (-0.000,0.270);
\coordinate (r9) at (-0.438,-0.438);
\coordinate (r10) at (-0.000,-0.620);
\coordinate (r11) at (-0.620,0.000);
\coordinate (r12) at (0.438,-0.438);
\coordinate (r13) at (-0.438,0.438);
\coordinate (r14) at (0.438,0.438);
\coordinate (r15) at (-0.707,-0.707);
\draw[hl] (r0)--(r1);
\draw[hl] (r0)--(r2);
\draw[hl] (r0)--(r3);
\draw[hl] (r0)--(r4);
\draw[hl] (r1)--(r4);
\draw[hl] (r1)--(r11);
\draw[hl] (r1)--(r15);
\draw[hl] (r2)--(r3);
\draw[hl] (r2)--(r10);
\draw[hl] (r2)--(r15);
\draw[den] (r3)--(r12);
\draw[den] (r3)--(r14);
\draw[den] (r4)--(r13);
\draw[den] (r4)--(r14);
\draw[hl] (r5)--(r6);
\draw[hl] (r5)--(r7);
\draw[hl] (r5)--(r9);
\draw[hl] (r5)--(r12);
\draw[hl] (r6)--(r8);
\draw[hl] (r6)--(r9);
\draw[hl] (r6)--(r13);
\draw[hl] (r7)--(r8);
\draw[hl] (r7)--(r12);
\draw[hl] (r7)--(r14);
\draw[hl] (r8)--(r13);
\draw[hl] (r8)--(r14);
\draw[den] (r9)--(r10);
\draw[den] (r9)--(r11);
\draw[den] (r10)--(r12);
\draw[hl] (r10)--(r15);
\draw[den] (r11)--(r13);
\draw[hl] (r11)--(r15);
\foreach \p in {0,1,2,3,4,5,6,7,8,9,10,11,12,13,14,15} \node at (r\p) {};
\end{tikzpicture}}

\section{A corrected twelve-loop coefficient}\label{app:twelve}

The twelve-loop correlator of~\cite{Bourjaily:2025iad} enters the computation at the next loop order with one coefficient corrected. Our end-to-end recomputation of the twelve-loop correlator starting from eleven loops (section~\ref{sec:checks}) agrees with~\cite{Bourjaily:2025iad} in $35{,}503{,}734$ of the $35{,}503{,}735$ nonzero coefficients. The exception is the $f$-graph with trivial numerator whose $d$-graph is
\begin{align}
\vcenter{\hbox{\figrowsix}}\ , \label{eq:row6graph}
\end{align}
with its eight triangles in red. Its published coefficient is $57/8$, and we find
\begin{align}
c^{(12)} = \frac{25}{8} \qquad\text{rather than}\qquad \frac{57}{8}\ . \label{eq:corrected}
\end{align}

This $f$-graph is one of the two twelve-loop $f$-graphs without a double triangle shown in~\cite{Bourjaily:2025iad}, which are invisible to the cusp rule at twelve loops and were fixed there by the triangle rule. Its $d$-graph has sixteen vertices, is 4-regular and 4-connected, and has $|\Aut|=16$. Its eight triangles are all faces and form one orbit of the automorphism group. It is the graph on the right in figure~1 of~\cite{Bourjaily:2025iad}. In the data that accompany~\cite{Bourjaily:2025iad}, in the file \texttt{planar\_graph\_data\_12.txt}, it is the $d$-graph in row $6$, counting from zero, and in our labelling (appendix~\ref{app:data}) it is
\begin{center}
\parbox{0.9\textwidth}{\centering\small\texttt{bcde,\allowbreak aelp,\allowbreak apkd,\allowbreak acmo,\allowbreak aonb,\allowbreak ghmj,\allowbreak fjni,\allowbreak fiom,\allowbreak gnoh,\allowbreak fklg,\allowbreak cpjm,\allowbreak bnjp,\allowbreak dkfh,\allowbreak eigl,\allowbreak dhie,\allowbreak blkc}}
\end{center}
All eight triangles of this graph shrink to the same image $M$, with $|\Aut(M)|=2$. Thus the graph occurs in just one triangle equation~\eqref{eq:trianglerule} and its weight in this equation is $8\cdot2/16=1$. The $17$ twelve-loop and $2$ eleven-loop terms with nonzero coefficients are listed in table~\ref{tab:row6}. Substituting the published values for all the other coefficients gives
\begin{align}
c^{(12)} - \frac{89}{8} = -8\ , \label{eq:row6}
\end{align}
which gives~\eqref{eq:corrected}. With $57/8$ the two sides differ by $4$.

Of the $77{,}060{,}875$ triangle equations at $12\to11$ the only one which the published twelve-loop coefficients fail to satisfy is precisely the equation at $M$. Replacing $57/8$ by $25/8$ makes all of them hold.

\begin{table}[h]
\centering
\small
\begin{tabular}{rrr@{\hspace{3em}}rrr}
\toprule
row & weight & $c^{(12)}$ & row & weight & $c^{(12)}$ \\
\midrule
6 & 1 & $c^{(12)}$ & 27{,}538 & 1 & $-\tfrac{9}{8}$ \\
233 & 1 & $\tfrac{5}{2}$ & 138{,}003 & 2 & $-1$ \\
2{,}392 & 2 & $\tfrac{1}{8}$ & 144{,}183 & 2 & $\tfrac{1}{2}$ \\
13{,}310 & 2 & $-1$ & 152{,}247 & 2 & $-\tfrac{1}{4}$ \\
15{,}631 & 2 & $\tfrac{3}{4}$ & 154{,}336 & 2 & $-\tfrac{7}{8}$ \\
15{,}679 & 2 & $-\tfrac{3}{4}$ & 665{,}281 & 2 & $-\tfrac{1}{2}$ \\
15{,}797 & 2 & $-\tfrac{5}{4}$ & 675{,}911 & 2 & $\tfrac{1}{4}$ \\
27{,}202 & 2 & $-1$ & 679{,}746 & 2 & $-\tfrac{1}{4}$ \\
27{,}261 & 1 & $-2$ & & & \\
\midrule
$68^*$ & 4 & $-1$ & $75^*$ & 2 & $-2$ \\
\bottomrule
\end{tabular}
\caption{Nonzero contributions to the triangle equation~\eqref{eq:row6}. The twelve-loop $f$-graphs have triangles which shrink to $M$ and the eleven-loop $f$-graphs have edges which collapse to the same image. The two starred rows are the eleven-loop $f$-graphs. For these rows the coefficients are $c^{(11)}$ and the weights include the factor $2$ of~\eqref{eq:trianglerule}. The weighted sums are $c^{(12)}-89/8$ on the twelve-loop side and $-8$ on the eleven-loop side. The row numbers refer to the $d$-graphs in \texttt{planar\_graph\_data\_12.txt} and \texttt{planar\_graph\_data\_11.txt} accompanying~\cite{Bourjaily:2025iad}, counted from zero and taken with their first numerator. The numerical coefficients are the published ones.}
\label{tab:row6}
\end{table}

Notice that the original check of the published twelve-loop data and the end-to-end recomputation both give~\eqref{eq:corrected} by way of the same triangle equation~\eqref{eq:row6}, and these determinations are therefore not independent.

An independent test is provided by the sixteen-point light-like limit~\eqref{eq:LLn}, which does not use the triangle rule. The companion paper~\cite{Dian:companion} computes this limit for the published twelve-loop correlator. The correction to this result is simply $(25/8-57/8)$ times the light-like limit of this particular $f$-graph, and this limit is nonzero. In every one of the four finite-field evaluations the tree-level amplitude squared computed from on-shell diagrams agrees with the correlator limit obtained with $25/8$ and disagrees with that obtained with $57/8$.

Note that this is the only occurrence of $57/8$ in the twelve-loop data, so with~\eqref{eq:corrected} the number of distinct twelve-loop values is $68$ rather than $69$. Our thirteen-loop computation takes~\eqref{eq:corrected} as input.

\bibliographystyle{JHEP}
\bibliography{refs}

\end{document}